\documentclass[10pt,a4paper]{article}
\usepackage[T1]{fontenc}
\usepackage[utf8]{inputenc}
\usepackage[british]{babel}
\usepackage{lmodern}
\usepackage[scaled=0.8]{DejaVuSansMono}
\newlength{\hangwd}
\usepackage[a4paper,left=60pt,right=50pt,top=42pt,bottom=42pt,headheight=12pt,headsep=16pt,footskip=30pt]{geometry}
\usepackage{amsmath,amssymb,amsthm}
\usepackage{booktabs}
\usepackage{tabularx}
\usepackage{array}
\usepackage{xcolor}
\usepackage{listings}
\usepackage{graphicx}
\usepackage{tikz}
\usetikzlibrary{arrows.meta,positioning}
\tikzset{aignode/.style={circle, draw, fill=white, inner sep=0pt, minimum size=6.2mm, font=\sffamily\footnotesize}, aigleaf/.style={aignode, line width=1.1pt}, aiginv/.style={densely dashed}, aigin/.style={inner sep=1pt, font=\footnotesize}, aigcone/.style={fill=black!13, rounded corners=2.5mm},
fasum/.pic={
\node[aignode] (-4) at (0, 0) {4}; \node[aignode] (-5) at (18, 0) {5}; \node[aignode] (-6) at (9, 13) {6};
\node[aignode] (-7) at (0, 26) {7}; \node[aignode] (-8) at (18, 26) {8}; \node[aignode] (-9) at (9, 39) {9};
\draw (-4) -- ++(-3.5, -8) node[aigin, below] {$a$}; \draw[aiginv] (-4) -- ++(3.5, -8) node[aigin, below] {$b$};
\draw[aiginv] (-5) -- ++(-3.5, -8) node[aigin, below] {$a$}; \draw (-5) -- ++(3.5, -8) node[aigin, below] {$b$};
\draw[aiginv] (-4) -- (-6); \draw[aiginv] (-5) -- (-6); \draw (-6) -- (-7); \draw[aiginv] (-6) -- (-8);
\draw (-7) -- ++(-5, -8) node[aigin, below] {$c$}; \draw[aiginv] (-8) -- ++(5, -8) node[aigin, below] {$c$};
\draw[aiginv] (-7) -- (-9); \draw[aiginv] (-8) -- (-9); \draw[aiginv] (-9) -- ++(0, 8) node[aigin, above] {$s$};
},
facarry/.pic={
\node[aignode] (-11) at (36, 26) {11}; \node[aignode] (-10) at (52, 26) {10}; \node[aignode] (-12) at (44, 39) {12};
\draw (-11) -- ++(4.5, -8) node[aigin, below] {$c$}; \draw (-10) -- ++(-3.5, -8) node[aigin, below] {$a$}; \draw (-10) -- ++(3.5, -8) node[aigin, below] {$b$};
\draw[aiginv] (-10) -- (-12); \draw[aiginv] (-11) -- (-12); \draw[aiginv] (-12) -- ++(0, 8) node[aigin, above] {$c_o$};
}}
\usepackage{algorithm}
\usepackage[noend]{algpseudocode}
\usepackage{enumitem}
\usepackage{changepage}
\usepackage{multicol}
\usepackage{titlesec}
\usepackage{titletoc}
\usepackage{caption}
\usepackage{fancyhdr}
\usepackage[skins,breakable]{tcolorbox}
\usepackage{microtype}
\DisableLigatures{encoding = *, family = tt*}
\usepackage[perpage,symbol*]{footmisc}
\usepackage[hidelinks]{hyperref}
\usepackage[capitalise,noabbrev]{cleveref}

\titleformat{\section}{\large\sffamily\bfseries\raggedright}{\llap{\thesection\hspace{0.9em}}}{0pt}{}
\titleformat{\subsection}{\normalsize\sffamily\bfseries\raggedright}{\llap{\thesubsection\hspace{1em}}}{0pt}{}
\titleformat{\paragraph}[runin]{\small\sffamily\bfseries}{}{0pt}{}
\titlespacing*{\section}{0pt}{30pt plus 6pt minus 3pt}{10pt plus 2pt}
\titlespacing*{\subsection}{0pt}{20pt plus 4pt minus 2pt}{8pt plus 1pt}
\titlespacing*{\paragraph}{0pt}{10pt plus 2pt minus 1pt}{0.8em}
\titleformat{\part}[display]{\sffamily\bfseries\raggedright}{\large Part \thepart}{3pt}{\LARGE}[\vspace{5pt}\titlerule]
\titlespacing*{\part}{0pt}{6pt}{14pt}
\newcommand{\tutpart}[2][]{\if\relax\detokenize{#1}\relax\part{#2}\else\part[#1]{#2}\fi}
\newcommand{\tutclosing}{\addtocontents{toc}{\protect\addvspace{5pt}}}
\titlecontents{part}[0pt]{\addvspace{5pt}\sffamily\bfseries}{Part \thecontentslabel\enspace}{}{\hfill\contentspage}
\titlecontents{section}[1.9em]{\addvspace{1.5pt}}{\contentslabel{1.9em}}{\hspace*{-1.9em}}{\titlerule*[0.7pc]{.}\contentspage}
\setlist{itemsep=2pt,parsep=0pt,topsep=5pt}
\fancyhfoffset[L]{\hangwd}
\fancypagestyle{plain}{\fancyhf{}\fancyfoot[C]{\small\sffamily\bfseries\thepage}}
\renewenvironment{abstract}{\small\noindent{\sffamily\bfseries Abstract}\par\smallskip\noindent\ignorespaces}{\par}
\newcommand{\frontline}[2]{\par\smallskip{\small\noindent{\sffamily\bfseries #1}\quad #2\par}}
\newenvironment{wide}{\begin{adjustwidth}{-\hangwd}{0pt}}{\end{adjustwidth}}

\newcommand{\code}[1]{\texttt{\detokenize{#1}}}
\newcommand{\tool}[1]{\textsf{#1}}
\newcommand{\hexw}[1]{\texttt{#1}}
\newcommand{\ER}{\mathrm{ER}}
\newcommand{\MED}{\mathrm{MED}}
\newcommand{\MSE}{\mathrm{MSE}}
\newcommand{\WCE}{\mathrm{WCE}}
\newcommand{\PWCE}{\mathrm{PWCE}}

\newtheoremstyle{tut}{0pt}{0pt}{}{}{\sffamily\bfseries}{}{0.7em}{\thmname{#1} \thmnumber{#2}\thmnote{\hspace{0.7em}\normalfont\itshape #3.}}
\theoremstyle{tut}

\newtheorem{example}{Example}
\tcbset{boydbox/.style={enhanced,breakable,frame hidden,interior hidden,boxrule=0pt,arc=0pt,outer arc=0pt,left skip=18pt,left=0pt,right=0pt,top=5pt,bottom=5pt,boxsep=0pt,fontupper=\small,before upper={\setlength{\parindent}{1.5em}},before skip=12pt plus 2pt,after skip=12pt plus 2pt,borderline north={0.4pt}{0pt}{black},borderline south={0.4pt}{0pt}{black},extras first={no borderline,borderline north={0.4pt}{0pt}{black}},extras middle={no borderline},extras last={no borderline,borderline south={0.4pt}{0pt}{black}}}}
\tcolorboxenvironment{example}{boydbox}
\tcolorboxenvironment{definition}{boydbox}

\definecolor{codebg}{gray}{0.95}
\lstdefinestyle{wide}{basicstyle=\ttfamily\small}
\lstdefinestyle{half}{basicstyle=\ttfamily\footnotesize}
\lstdefinestyle{long}{basicstyle=\ttfamily\footnotesize}

\begin{document}

\hypersetup{pdftitle={Exhaustive Bit-Parallel Simulation Using SIMD Extensions: A Tutorial, with the Error Analysis of Approximate Circuits as an Application}}

\thispagestyle{plain}
\vspace*{6pt}
\begin{flushleft}
{\sffamily\bfseries\LARGE Exhaustive Bit-Parallel Simulation Using SIMD Extensions\par}
\vspace{10pt}
{\sffamily\bfseries\large A Tutorial, with the Error Analysis of Approximate Circuits as an Application\par}
\vspace{16pt}
{\large S Ramprasath\par}
\vspace{3pt}
{\small Department of Electrical Engineering \par Indian Institute of Technology Madras\par}
\end{flushleft}
\vspace{4pt}
\hrule
\vspace{12pt}

\begin{abstract}
Bit-parallel logic simulation packs multiple independent states, such as input patterns, into a single machine word. Each bit of a machine word holds one pattern, and each gate in the circuit is one bitwise operation. In modern CPUs, the word can be a 64-bit general-purpose register or a register of one of the single-instruction-multiple-data (SIMD) extensions, which holds 128, 256 or 512 bits. This tutorial shows how to build a bit-parallel simulator that utilises the SIMD extensions. It also shows how far exhaustive simulation, over all $2^n$ input assignments of an $n$-input circuit, can be taken. Part I builds the simulator one piece at a time and illustrates each piece using a full adder. Input assignments are laid out in lanes, words and blocks. Gates are written as machine instructions that keep their operands and results in SIMD registers. Instructions are chosen as in technology mapping. Part II applies the simulator to the error analysis of approximate circuits. We compute the error rate, mean error distance, mean squared error, worst-case error and its probability exactly. The computation works on whole registers, using bit-sliced arithmetic and population counts. The $2^{32}$ assignments of a pair of 16-bit multipliers take 2.0\,s on one core with AVX-512. On the 240 pairs of an exact and an approximate circuit that the model counter VACSEM finishes, our tool takes 171\,s in total, including building the miters, whereas VACSEM takes 5033\,s. An open-source implementation of this approach accompanies this text.
\end{abstract}

\frontline{Keywords}{Logic simulation, bit-parallel simulation, SIMD, AVX2, AVX-512, NEON, just-in-time compilation, technology mapping, approximate computing, error metrics.}
\frontline{Code and data}{\url{https://github.com/srini229/sim_simd}}

\vspace{6pt}
\hrule

{\small\setcounter{tocdepth}{1}\setlength{\columnsep}{24pt}\makeatletter\renewcommand{\tableofcontents}{\subsection*{\contentsname}\begin{multicols}{2}\@starttoc{toc}\end{multicols}}\makeatother\tableofcontents}
\markboth{}{}

\section{Introduction}
\label{sec:intro}

Logic simulation computes the outputs of a circuit for given inputs. Verification, test generation, and logic synthesis rely heavily on it. Simulators have long evaluated many input patterns at once. Each bit of a machine word holds one pattern, and each gate is one bitwise operation. On a modern CPU, the word can be a register of the single-instruction-multiple-data (SIMD) extensions. Such a register has 256 bits with AVX2, 512 with AVX-512 and 128 with ARM NEON. A single instruction then evaluates a gate on that many patterns. A simulator built on these registers can evaluate gates at about the rate of the CPU clock, each on 128, 256 or 512 patterns.

At that rate, \emph{exhaustive} simulation over all $2^n$ input assignments becomes practical for circuits that are usually considered too large for it. For example, the miter of two 16-bit multipliers has about two thousand gates and $2^{32}$ assignments, and takes a few seconds. Exhaustive simulation gives exact answers to questions that are otherwise posed to formal tools. Examples are how much an approximate circuit errs and whether two circuits are equivalent.

This tutorial builds such a simulator one piece at a time. It is organised in two parts.
\begin{itemize}
\item \emph{Part I, simulation} (\cref{sec:basics,sec:simd-sim,sec:eval,sec:isel}). We start from one input pattern and a full adder. We pack eight patterns into a byte and then lay all $2^n$ patterns out in registers. The gates are written as their corresponding assembly instructions with their values in registers. The instructions for the circuit are chosen in the same way that a technology mapper chooses cells in synthesis.
\item \emph{Part II, an application} (\cref{sec:error,sec:miter,sec:abs,sec:results}). The error metrics of an approximate circuit are defined over all inputs. Exhaustive simulation therefore computes them exactly. We define the metrics and build the circuit whose outputs are the error. We then compute the metrics on whole registers using bit-sliced arithmetic and population counts. The steps are demonstrated on 3-bit and 4-bit adders. Finally, we measure the simulator on two sets of benchmarks and compare it with a model counter. %
\end{itemize}

The building blocks for this approach already exist in the literature. Parallel-pattern simulation holds many input patterns in the bits of a word and evaluates a gate by one bitwise operation. Compiling the gates into assembly instructions for it goes back to HSS~\cite{hss}. Generating such code at run time, for input that is known only then, is just-in-time compilation~\cite{aycock}. Truth tables computed by bitwise operations on the tables of the variables can be found in a textbook~\cite{knuth4a}. They form the basis of the simulators in ABC~\cite{abc} and mockturtle~\cite{mockturtle}. Arithmetic on bit-slices has been used for fast ciphers since Biham's DES~\cite{biham}, and later on SIMD registers~\cite{kasper}. Evicting the value whose next use is furthest away is Belady's rule~\cite{belady}. Covering a graph with cuts of least area flow is the method of lookup-table mappers~\cite{flowmap,areaflow,prioritycuts}. This tutorial aims to fit all these approaches together into a working tool and covers the following:
\begin{itemize}
\item bit-parallel simulation from first principles on a full adder and then in registers of any width (\cref{sec:basics,sec:simd-sim});
\item the generation of assembly instructions for the gates, with inputs and results stored in registers (\cref{sec:eval});
\item the choice of instructions for a given circuit, posed as a covering problem, which makes the instruction generator portable across three example instruction sets (\cref{sec:isel});
\item the error metrics of approximate circuits computed on bit-slices, with the result checked against the output of the program (\cref{sec:error,sec:miter,sec:abs});
\item measurements of what wide registers and three-input instructions contribute, and a comparison with a model counter (\cref{sec:results}).
\end{itemize}

Every assignment is simulated, so the method is limited by $2^n$. In practice, 32 inputs take seconds on one core, and up to 40 inputs remain practical, at minutes. Beyond that, the exponential growth in the number of input assignments makes exhaustive simulation infeasible within a time bound. \Cref{sec:limits} discusses where the boundary lies. Within this boundary, the method has two properties that the formal methods lack. Its run time is known beforehand. All five error metrics are computed in a single pass.

\paragraph*{The program} A single C\texttt{++} file, \code{sim.cc}\footnote{\href{https://github.com/srini229/sim_simd/blob/main/sim.cc}{\code{https://github.com/srini229/sim_simd/blob/main/sim.cc}}}, implements the entirety of this tutorial. The file works on x86-64 and ARM64 machines with AVX2, AVX-512 or AArch64 NEON instructions. The executable built from it is called \tool{sim}, and the rest of the tutorial refers to it by this name. %

\tutpart{Simulation}
\label{part:sim}

This part builds the simulator. It starts with simulating a full adder one pattern at a time, followed by packing many patterns into a word and simulating several such words simultaneously. It then maps the gates to the underlying machine instructions.

\section{Logic simulation}
\label{sec:basics}

\subsection{One pattern at a time}

A combinational circuit consists of an interconnection of logic gates without any memory elements or feedback loops. Each logic gate computes a Boolean function of its \emph{fanins}, which are either inputs of the circuit or outputs of other gates. Some of the gates drive the outputs of the circuit. An input pattern assigns \code{0} or \code{1} to every input. To \emph{simulate} the circuit on a pattern is to compute the value of every gate. Since there are no loops, the gates can be ordered \emph{topologically}, so that every gate comes after its fanins. One pass over the gates in that order, with one operation per gate, gives all the values.

\begin{example}[A full adder]
\label{ex:fa}
A full adder adds three bits $a$, $b$ and $c$ into a sum bit $s$ and a carry $c_o$, so that $a + b + c = 2 c_o + s$. As a contrived case, the full adder is built from the five gates below:
\begin{align*}
x &= a \oplus b, & s &= x \oplus c, \\
g &= a \land b, & p &= x \land c, & c_o &= g \lor p.
\end{align*}
In the order $x, s, g, p, c_o$, each gate follows its fanins. For the pattern $a = 1$, $b = 1$, $c = 0$, the pass gives $x = 0$, $s = 0$, $g = 1$, $p = 0$ and $c_o = 1$. The three bits thus add up to 2. The circuit has $2^3 = 8$ input patterns, so its whole truth table takes eight passes.
\end{example}

\subsection{Many patterns in a word}
\label{sec:bitpar}

The pass above does not use the fact that a value is a single bit. The AND instruction of a processor operates on a whole word, and each bit position is independent of the others. Suppose that bit $\ell$ of every word holds the value of its signal under pattern number $\ell$. The same pass, with the same number of instructions, then simulates as many patterns as the word has bits. We call bit position $\ell$ \emph{lane} $\ell$. This is \emph{bit-parallel} simulation, also called parallel-pattern simulation. It only requires every gate to be a bitwise instruction or a short sequence of them. This holds for every gate of a logic netlist.

\begin{example}[The full adder in eight lanes]
\label{ex:fa-lanes}
Consider words of eight bits with pattern $\ell$ in lane $\ell$. Let $a$, $b$ and $c$ be bits 0, 1 and 2 of $\ell$. Then $a$ is 1 in the odd lanes, $b$ in lanes 2, 3, 6 and 7, and $c$ in lanes 4 to 7. Written with lane 7 on the left, the three input words are \hexw{aa}, \hexw{cc} and \hexw{f0} in hexadecimal. One pass over the five gates gives
\begin{center}
\small
\setlength{\tabcolsep}{8pt}
\begin{tabular}{@{}lcc@{}}
\toprule
signal & lanes $7 \dots 0$ & hex \\
\midrule
$a$ & \texttt{10101010} & \hexw{aa} \\
$b$ & \texttt{11001100} & \hexw{cc} \\
$c$ & \texttt{11110000} & \hexw{f0} \\
\midrule
$x = a \oplus b$ & \texttt{01100110} & \hexw{66} \\
$s = x \oplus c$ & \texttt{10010110} & \hexw{96} \\
$g = a \land b$ & \texttt{10001000} & \hexw{88} \\
$p = x \land c$ & \texttt{01100000} & \hexw{60} \\
$c_o = g \lor p$ & \texttt{11101000} & \hexw{e8} \\
\bottomrule
\end{tabular}
\end{center}
Lane 3 is the pattern of \cref{ex:fa} ($\ell = 011_2$, so $a = b = 1$ and $c = 0$). Bit 3 of each word is the value found there. Five bitwise operations have thus simulated all eight patterns. The two output words are the truth tables of the outputs. %
\end{example}

This idea has a long history. HSS~\cite{hss} combined it with compiled code, using one machine instruction sequence per gate, for 16 or 32 patterns at a time. Current logic-synthesis tools use it for both random and exhaustive simulation. ABC~\cite{abc} simulates its circuits on arrays of words, and mockturtle~\cite{mockturtle} on truth-table objects. Both interpret the circuit with a loop over the words of the fanins of each node. Verilator~\cite{verilator} compiles register-transfer-level designs for simulation. However, it operates on the words of the design and not on patterns in parallel.

The same layout is known in cryptography as \emph{bit-slicing}. Biham~\cite{biham} wrote DES as a circuit and ran it on 64 blocks at once, with one block per bit of a 64-bit register. The processor is then viewed as a SIMD machine of 64 one-bit processors. Later ciphers were bit-sliced on 128-bit SIMD registers~\cite{kasper}. We adopt from that line of work the practice of computing \emph{everything} on slices. This includes the gates of the circuit and also whatever is computed from its outputs afterwards (\cref{sec:abs}).

\subsection{Exhaustive patterns}
\label{sec:exh}

The input words determine what a run computes. In \cref{ex:fa-lanes}, input $i$ takes bit $i$ of the lane number, so the lanes go through every assignment once. The simulation is then \emph{exhaustive}, and each output word is the truth table of its output. For up to six inputs, the patterns fit a 64-bit word as the constants \hexw{aaaa\ldots}, \hexw{cccc\ldots}, \hexw{f0f0\ldots}, \hexw{ff00\ldots}, \hexw{ffff0000\ldots} and \hexw{ffffffff00000000}. Knuth~\cite{knuth4a} and the synthesis tools compute truth tables in this way. \Cref{sec:layout} extends the layout to any number of inputs.

The use of the output words depends on the application. For example, the \emph{population count} (\code{popcnt}) instruction can be used to count the number of ones in an output word, which is the number of patterns on which that output is 1.

\begin{example}[Counting on the full adder]
\label{ex:fa-count}
In \cref{ex:fa-lanes}, the sum word \hexw{96} is $10010110_2$ and has four ones. The sum is therefore 1 on four of the eight patterns. The carry word \hexw{e8} also has four ones. The word $s \land c_o = \hexw{80}$ has a single one, in lane 7. This is the only pattern with both outputs at 1. The word $s \oplus c_o = \hexw{7e}$ has six ones. The two outputs therefore differ on six patterns, namely all but $000$ and $111$.
\end{example}

\subsection{And-inverter graphs}
\label{sec:aig}

Simulators and synthesis tools hold a circuit in a form with a single kind of gate. The usual form is the \emph{and-inverter graph} (AIG)~\cite{aig}. Every node is a two-input AND, and every edge may carry an inversion. An OR is an AND with all three of its edges inverted, by De Morgan's rule. An XOR takes three nodes, $a \oplus b = \neg(\neg(a \land \neg b) \land \neg(\neg a \land b))$. A simulator receives such graphs more often than netlists of richer gates. Part of what follows is about recovering single instructions from this form. For example, an XOR is one instruction and not three.

\begin{example}[The full adder as an AIG]
\label{ex:fa-aig}
With each XOR as three nodes, the five gates of \cref{ex:fa} are nine AND nodes. Nodes 1 to 3 are $a$, $b$ and $c$, and \code{~} marks an inverted fanin. Each node is listed with its word on the eight patterns of \cref{ex:fa-lanes}:
\begin{lstlisting}
node  4 = AND( 1,  ~2)    22    a and not b
node  5 = AND(~1,   2)    44    not a and b
node  6 = AND(~4,  ~5)    99    the complement of x = a xor b
node  7 = AND( 3,   6)    90    c and not x
node  8 = AND(~3,  ~6)    06    not c and x
node  9 = AND(~7,  ~8)    69    the complement of the sum
node 10 = AND( 1,   2)    88    g = a and b
node 11 = AND( 3,  ~6)    60    p = c and x
node 12 = AND(~10, ~11)   17    the complement of the carry
\end{lstlisting}
Node 4 is $\hexw{aa} \land \neg\hexw{cc} = \hexw{aa} \land \hexw{33} = \hexw{22}$, and node 6 is $\neg\hexw{22} \land \neg\hexw{44} = \hexw{dd} \land \hexw{bb} = \hexw{99}$. This is the complement of $x = \hexw{66}$. Nodes 8 and 11 read node 6 inverted, which gives $x$. Node 7 reads it as it is, which gives $\neg x$. The sum is the negation of node 9, $\neg\hexw{69} = \hexw{96}$, and the carry is the negation of node 12, $\neg\hexw{17} = \hexw{e8}$. These are the output words of \cref{ex:fa-lanes}. The file \code{fa5.v}\footnotemark of the repository holds the five gates as a gate-level Verilog netlist, and the library \code{gates.genlib}\footnotemark{} gives the function of each of its cells. This is the graph that \tool{sim} builds from them (\cref{sec:isel}). The first line of the program's output gives the number of nodes:
\begin{lstlisting}
$ ./sim examples/fa5.v examples/gates.genlib
inputs 3 (3 enumerated), error bits 2, ANDs 9
...
\end{lstlisting}
The two outputs appear as error bits, which Part II explains. %
\end{example}
\addtocounter{footnote}{-1}\footnotetext{\href{https://github.com/srini229/sim_simd/blob/main/examples/fa5.v}{https://github.com/srini229/sim\_simd/blob/main/examples/fa5.v}}
\stepcounter{footnote}\footnotetext{\href{https://github.com/srini229/sim_simd/blob/main/examples/gates.genlib}{\code{https://github.com/srini229/sim_simd/blob/main/examples/gates.genlib}}}

\section[SIMD extensions]{Simulation with SIMD extensions}
\label{sec:simd-sim}

\subsection{What the extensions offer}
\label{sec:simd}

A gate evaluated on lanes needs an instruction that acts on each bit of a register independently of its neighbours. The SIMD instructions that support this behaviour are the small family of bitwise logical operations in \cref{tab:simd}. Three properties of an extension determine how well it can be utilised:
\begin{itemize}
\item the \emph{width} of a register: 128, 256 or 512 lanes per instruction;
\item the \emph{number} of registers, 16 or 32: more registers mean fewer memory load and store operations;
\item the \emph{functions} available in one instruction, and whether an instruction must overwrite one of its operands.
\end{itemize}
\begin{table}[htb]
\centering
\small
\caption{Bitwise instructions of the SIMD extensions used here. $d$ is the destination; a destructive instruction also reads it.}
\label{tab:simd}
\setlength{\tabcolsep}{3pt}
\begin{tabularx}{\columnwidth}{@{}lccX@{}}
\toprule
Extension & Bits & Regs. & Bitwise instructions \\
\midrule
AVX2 & 256 & 16 & \code{vpand} $a \land b$, \code{vpor} $a \lor b$, \code{vpxor} $a \oplus b$, \code{vpandn} $\neg a \land b$; the second operand may be in memory \\
AVX-512 & 512 & 32 & the same in their 512-bit forms, and \code{vpternlogq}: any function of $d$, $a$ and $b$, given by an 8-bit truth table (destructive) \\
NEON & 128 & 32 & \code{and}, \code{orr}, \code{eor}, \code{bic} $a \land \neg b$, \code{orn} $a \lor \neg b$, \code{not}; \code{bsl}, \code{bit}, \code{bif}: a multiplexer on $d$, $a$, $b$ (destructive) \\
NEON, SHA3 & 128 & 32 & in addition \code{eor3} $a \oplus b \oplus c$ and \code{bcax} $a \oplus (b \land \neg c)$ \\
\bottomrule
\end{tabularx}
\end{table}
AVX2 has four two-input functions on 256-bit registers~\cite{intelsdm}. Each writes a third register, so no operand is overwritten. AVX-512 doubles the width and the number of registers. It also adds \code{vpternlogq}, which computes any of the 256 functions of three inputs. The truth table is given as its 8-bit immediate operand, and its first input is also its destination. The Advanced SIMD extension of the 64-bit ARM architecture (NEON) has 32 registers of 128 bits~\cite{armarm}. It has the AND and OR with one inverted input, and three forms of a bitwise multiplexer that overwrite one input. %
A population count (\code{popcnt}) instruction computes the number of ones in a register. An extension of AVX-512 has a population count on 64-bit elements (\code{vpopcntq}). Fast population counts can also be built from AVX2 instructions~\cite{mula}. %

\begin{example}[Instructions]
\label{ex:insn}
Take the input words of \cref{ex:fa-lanes}, $a = \hexw{aa}$, $b = \hexw{cc}$ and $c = \hexw{f0}$, as one byte of three registers. The result of each instruction is a truth table:
\begin{center}
\small
\setlength{\tabcolsep}{8pt}
\begin{tabular}{@{}lll@{}}
\toprule
instruction & function & result \\
\midrule
\code{vpandn} & $\neg a \land b = \hexw{55} \land \hexw{cc}$ & \hexw{44} \\
\code{bic} & $a \land \neg b = \hexw{aa} \land \hexw{33}$ & \hexw{22} \\
\code{orn} & $a \lor \neg b = \hexw{aa} \lor \hexw{33}$ & \hexw{bb} \\
\code{bsl}, selector $c$ & $(c \land a) \lor (\neg c \land b) = \hexw{a0} \lor \hexw{0c}$ & \hexw{ac} \\
\code{bcax} & $a \oplus (b \land \neg c) = \hexw{aa} \oplus \hexw{0c}$ & \hexw{a6} \\
\code{eor3} & $a \oplus b \oplus c$ & \hexw{96} \\
\code{vpternlogq}, table \hexw{e8} & the majority of $a$, $b$, $c$ & \hexw{e8} \\
\bottomrule
\end{tabular}
\end{center}
The last two results are the sum and the carry of the full adder, each from one instruction. With the two-input instructions of AVX2, the same adder takes the five gates of \cref{ex:fa}.
\end{example}

\subsection{Lanes, words and blocks}
\label{sec:layout}

Each value is kept as a vector of $W$ 64-bit words, which gives $64W$ lanes. One AVX2 register corresponds to $W = 4$, one AVX-512 register to $W = 8$ and one NEON register to $W = 2$. A \emph{block} is one evaluation of every gate on those lanes. We describe $W = 4$. The other widths differ only in how many inputs select a word. In block $\beta$, word $w$ and lane $\ell$ sits the assignment
\[ x = 256\beta + 64w + \ell, \]
whose bit $i$ is the value of input $i$. Hence,
\begin{itemize}
\item inputs 0--5 take bit $i$ of $\ell$, the same in every word and block: the fixed patterns \hexw{aaaa\ldots}, \hexw{cccc\ldots}, \hexw{f0f0\ldots}, \hexw{ff00\ldots}, \hexw{ffff0000\ldots} and \hexw{ffffffff00000000};
\item inputs 6 and 7 take bits 0 and 1 of $w$: all zeros or all ones in each word, selecting the word;
\item inputs 8 and up take bit $i - 8$ of $\beta$: all zeros or all ones in the whole block.
\end{itemize}
Exhaustive enumeration runs blocks $\beta = 0, \dots, 2^n/256 - 1$. Every assignment appears in exactly one lane of one block (\cref{tab:layout}). From one block to the next, only the inputs from 8 upwards can change. Two of them change on average, as in any binary counter. Over all blocks, the words of input $i$ are the truth table of $x_i$ as a function of the $n$ inputs. Similarly, the words of each gate are its truth table, 256 bits at a time. This is the layout of the truth tables in ABC~\cite{abc} and in Knuth~\cite{knuth4a}. The difference is that the $2^n$-bit tables are never stored. Only their ones are counted, one block at a time, so the memory in use does not grow with $n$. With fewer than 8 inputs, a single block is run, and a mask disables the lanes past $2^n$.

\begin{table}[htb]
\centering
\small
\caption{Where each assignment sits, for $n = 10$ inputs and 256-bit registers.}
\label{tab:layout}
\begin{tabular}{@{}rrrrl@{}}
\toprule
assignment $x$ & block $\beta$ & word $w$ & lane $\ell$ & inputs $9..0$ \\
\midrule
0 & 0 & 0 & 0 & \code{00 00 000000} \\
63 & 0 & 0 & 63 & \code{00 00 111111} \\
64 & 0 & 1 & 0 & \code{00 01 000000} \\
255 & 0 & 3 & 63 & \code{00 11 111111} \\
256 & 1 & 0 & 0 & \code{01 00 000000} \\
1023 & 3 & 3 & 63 & \code{11 11 111111} \\
\bottomrule
\end{tabular}
\end{table}
\begin{example}[Six inputs: one word]
\label{ex:add3-lanes}
Let the six inputs be the bits of two 3-bit numbers, $a_0, a_1, a_2, b_0, b_1, b_2$ in this order. Lane $\ell$ then holds $a = \ell \bmod 8$ and $b = \lfloor \ell / 8 \rfloor$, and word 0 holds all 64 assignments. Read from the right, the input words are
\begin{lstlisting}
var 1 word 0: aaaaaaaaaaaaaaaa   a0: odd lanes
var 2 word 0: cccccccccccccccc   a1
var 3 word 0: f0f0f0f0f0f0f0f0   a2
var 4 word 0: ff00ff00ff00ff00   b0: lanes 8-15, ...
var 5 word 0: ffff0000ffff0000   b1
var 6 word 0: ffffffff00000000   b2: lanes 32-63
\end{lstlisting}
and lane 18 ($010\,010_2$) is $a = 2$, $b = 2$. The gate $a_0 \land b_0$ is $\hexw{aaaa\ldots} \land \hexw{ff00ff00\ldots} = \hexw{aa00aa00aa00aa00}$. It has ones in the odd lanes of bytes 1, 3, 5 and 7, where $b_0 = 1$.
\end{example}

\begin{example}[Eight inputs: one register]
\label{ex:add4-lanes}
With two 4-bit numbers, $a_0..a_3, b_0..b_3$, inputs 6 and 7 are $b_2$ and $b_3$. Word $w$ thus holds the 64 assignments with $b_2 = w \bmod 2$ and $b_3 = \lfloor w/2 \rfloor$. All 256 lanes are used, in one block.
\end{example}

At full size, a circuit with 32 inputs takes inputs 8--31 from the block index. The run then consists of $2^{32}/256 = 16\,777\,216$ blocks.

\subsection{Multiple threads}
\label{sec:threads}

Blocks are independent of each other. Hence, of $t$ threads, thread $k = 0, \dots, t-1$ takes the range $[Bk/t, B(k+1)/t)$ of the $B$ blocks. Each thread has its own values and its own totals of the quantities that are counted. The totals are combined at the end, so the output does not depend on $t$. %
\tool{sim} runs on one thread unless the environment variable \code{SIM_THREADS} has a value greater than 1.

\begin{example}[Two threads on four blocks]
\label{ex:threads}
With the ten inputs of \cref{tab:layout}, a run has four blocks, and input 8 is bit 0 of the block index. Consider the gate $y = x_0 \land x_8$. Its output $y$ is zero in blocks 0 and 2, where $x_8 = 0$. In blocks 1 and 3, $y = x_0$, which has 128 ones in its 256 lanes. With two threads, the first thread takes blocks 0 and 1, and the second handles blocks 2 and 3. Each thread counts 128 ones of $y$, in block 1 and in block 3. Their totals add up to 256, as with one thread.
\end{example}

\section{Evaluating the gates}
\label{sec:eval}

Each block loads the input words and then evaluates the gates in topological order. \tool{sim} evaluates them with machine code that it writes for the circuit at hand. The code is a list of SIMD instructions, without a loop or a branch. This section describes how a list of instructions becomes such code and how the code is executed. \Cref{sec:isel} then describes how the instructions are chosen.

\subsection{Branch-free code}
\label{sec:codegen}

The \textit{code generator} takes a list of \emph{instructions}, where each instruction computes one value as a bitwise function of two or three earlier values. For the full adder, the list is the five gates of \cref{ex:fa}. The generator writes the code in one pass over the list. AVX2 is used as the running example to illustrate this process.

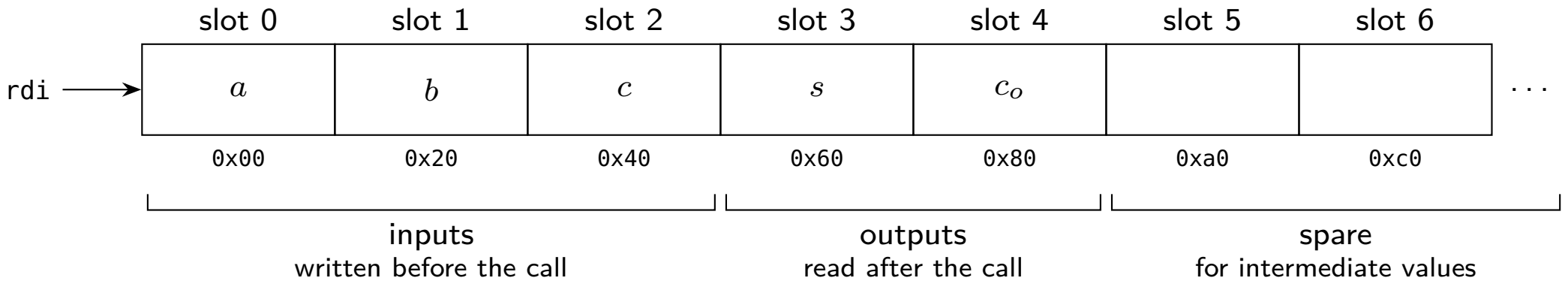
\begin{figure}[H]
\centering
\begin{tikzpicture}[x=1mm, y=1mm, >=Stealth, font=\sffamily\footnotesize, cell/.style={draw, minimum width=17mm, minimum height=8mm, inner sep=0pt, align=center}]
\foreach \k/\v/\o in {0/a/0x00, 1/b/0x20, 2/c/0x40, 3/s/0x60, 4/c_o/0x80, 5/{}/0xa0, 6/{}/0xc0}
{
\node[cell] (m\k) at (17*\k, 0) {$\v$};
\node[anchor=south, inner sep=0pt] at (17*\k, 5.2) {slot \k};
\node[anchor=north, inner sep=0pt, font=\ttfamily\scriptsize] at (17*\k, -5.2) {\o};
}
\node[anchor=west, inner sep=0pt] at (112, 0) {\dots};
\node[anchor=east, inner sep=0pt, font=\ttfamily\footnotesize] (rdi) at (-16.5, 0) {rdi};
\draw[->] (rdi.east) ++(1, 0) -- (m0.west);
\foreach \l/\r/\t/\u in {-8/42/inputs/written before the call, 43/76/outputs/read after the call, 77/116.5/spare/for intermediate values}
{
\draw (\l, -9.2) -- (\l, -10.6) -- (\r, -10.6) -- (\r, -9.2);
\node[anchor=north, inner sep=0pt, align=center] at ({(\l + \r) / 2}, -11.6) {\t\vphantom{b}\\[-1.5pt]{\scriptsize \u}};
}
\end{tikzpicture}
\caption{The slots of the full adder of \cref{ex:fa}, the memory that its code works on. Slot $k$ is the 32 bytes at \code{[rdi + 32*k]}, one bit for each of the 256 lanes. The spare slots take intermediate values that have no register.}
\label{fig:slots}
\end{figure}

\emph{Slots.} The code works on an array of \emph{slots} in memory. A slot holds one value on all the lanes of a register, which is 32 bytes for AVX2. Each input and each output of the circuit has a slot. The loop over the blocks writes the slots of the inputs before it calls the code and reads the slots of the outputs afterwards (\cref{sec:layout}). \Cref{fig:slots} shows the slots of the full adder.

\emph{Instructions.} AVX2 has \code{vpand}, \code{vpor}, \code{vpxor} and \code{vpandn}. Each writes its result to a third register. The first operand is a register. The second is a register or a slot in memory, at \code{[rdi + 32*slot]}. A value in memory is read directly when it is the second operand, and is loaded into a register only when it is the first.

\begin{example}[The code of the full adder]
\label{ex:code}
\Cref{fig:code} shows the complete code for the five gates of \cref{ex:fa}. Slots 0 to 2 hold $a$, $b$ and $c$, and a slot is 32 bytes, so \texttt{0x20(\%rdi)} is $b$ and \texttt{0x40(\%rdi)} is $c$. Only $a$ is loaded, because it is the first operand of the first instruction. $b$ and $c$ are read from their slots by the instructions that need them. The gate $g = a \land b$ is the last to read $a$, so its result takes the register of $a$. Likewise, $p$ takes the register of $x$, and the carry takes that of $g$. The five gates are thus five logic instructions in three registers, with one load and two stores.
\end{example}
\begin{figure}[htb]
\begin{lstlisting}[style=wide]
 0: c5 fd 6f 47 00          vmovdqa 0x0(%rdi),%ymm0        ; load a (0x0) into ymm0
 5: c5 fd ef 4f 20          vpxor   0x20(%rdi),%ymm0,%ymm1 ; x (ymm1) = a (ymm0) ^ b (0x20)
 a: c5 f5 ef 57 40          vpxor   0x40(%rdi),%ymm1,%ymm2 ; s (ymm2) = x (ymm1) ^ c (0x40)
 f: c5 fd db 47 20          vpand   0x20(%rdi),%ymm0,%ymm0 ; g (ymm0) = a (ymm0) & b (0x20), a no longer needed
14: c5 f5 db 4f 40          vpand   0x40(%rdi),%ymm1,%ymm1 ; p (ymm1) = x (ymm1) & c (0x40), x no longer needed
19: c5 fd eb c1             vpor    %ymm1,%ymm0,%ymm0      ; carry (ymm0) = g (ymm0) | p (ymm1)
1d: c5 fd 7f 57 60          vmovdqa %ymm2,0x60(%rdi)       ; store sum (ymm2) in slot 3
22: c5 fd 7f 87 80 00 00 00 vmovdqa %ymm0,0x80(%rdi)       ; store carry (ymm0) in slot 4
2a: c5 f8 77                vzeroupper
2d: c3                      ret
\end{lstlisting}
\caption{Assembly instructions of the five gates of the full adder of \cref{ex:fa}, as generated by \tool{sim}. The comment beside each instruction, added by hand, describes the operation and the register or memory location of each operand. With the argument \code{--asm}, \tool{sim} writes a similar listing with its own comments.}
\label{fig:code}
\end{figure}

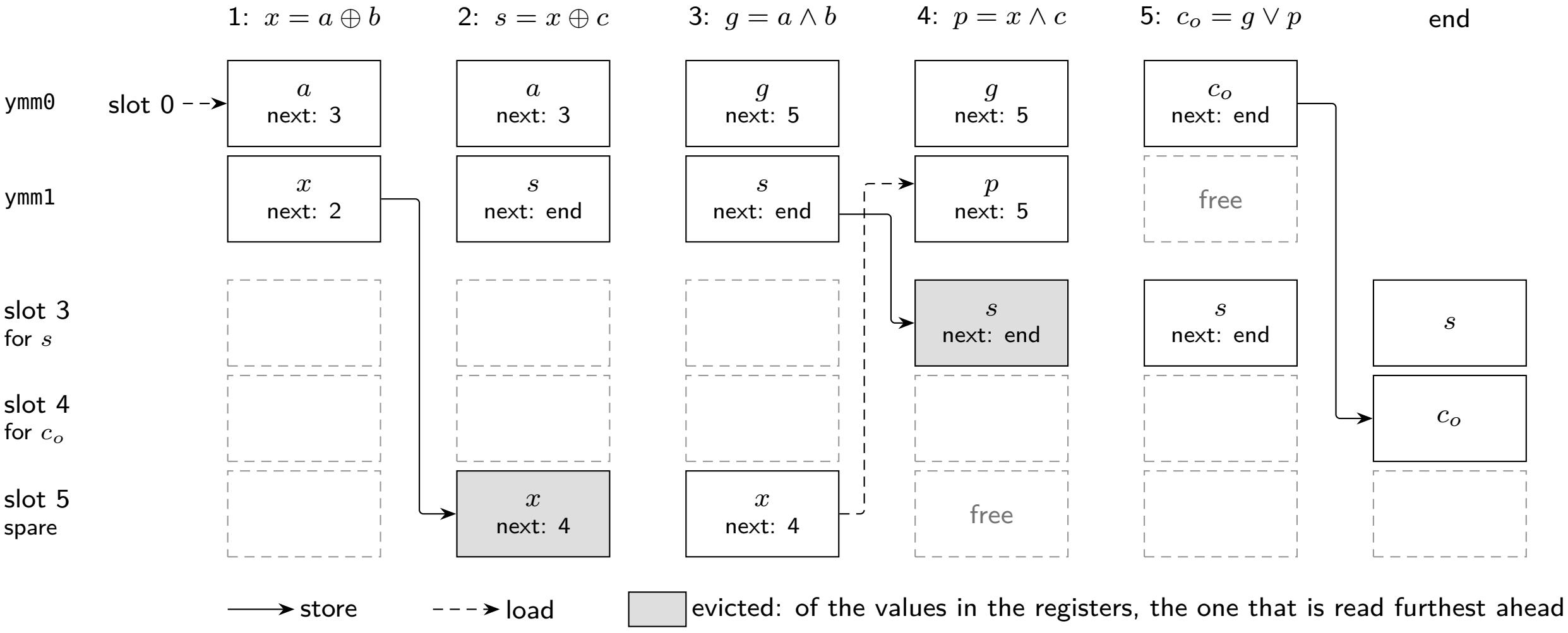
\begin{figure}[H]
\centering
\begin{tikzpicture}[x=1mm, y=1mm, >=Stealth, font=\sffamily\footnotesize, cell/.style={draw, minimum width=16mm, minimum height=9mm, inner sep=0pt, align=center}, none/.style={cell, draw=black!40, densely dashed, text=black!55}, evicted/.style={cell, fill=black!13}, mv/.style={->, rounded corners=1.2pt}, ld/.style={mv, densely dashed}]
\newcommand{\val}[2]{$#1$\\[-1.5pt]{\scriptsize next: #2}}
\foreach \k/\t in {1/{1:\enspace $x = a \oplus b$}, 2/{2:\enspace $s = x \oplus c$}, 3/{3:\enspace $g = a \land b$}, 4/{4:\enspace $p = x \land c$}, 5/{5:\enspace $c_o = g \lor p$}, 6/{end}}
\node[inner sep=0pt] at (7.5 + 24*\k, 0) {\t};
\foreach \y/\t in {-9/ymm0, -19/ymm1}
\node[anchor=west, inner sep=0pt, font=\ttfamily\footnotesize] at (0, \y) {\t};
\foreach \y/\t/\u in {-32/slot 3/for $s$, -42/slot 4/for $c_o$, -52/slot 5/spare}
\node[anchor=west, inner sep=0pt, align=left] at (0, \y) {\t\\[-1.5pt]{\scriptsize \u}};
\node[cell] (a1) at (31.5, -9) {\val{a}{3}};
\node[cell] (a2) at (55.5, -9) {\val{a}{3}};
\node[cell] (a3) at (79.5, -9) {\val{g}{5}};
\node[cell] (a4) at (103.5, -9) {\val{g}{5}};
\node[cell] (a5) at (127.5, -9) {\val{c_o}{end}};
\node[cell] (b1) at (31.5, -19) {\val{x}{2}};
\node[cell] (b2) at (55.5, -19) {\val{s}{end}};
\node[cell] (b3) at (79.5, -19) {\val{s}{end}};
\node[cell] (b4) at (103.5, -19) {\val{p}{5}};
\node[none] (b5) at (127.5, -19) {free};
\node[none] (c1) at (31.5, -32) {};
\node[none] (c2) at (55.5, -32) {};
\node[none] (c3) at (79.5, -32) {};
\node[evicted] (c4) at (103.5, -32) {\val{s}{end}};
\node[cell] (c5) at (127.5, -32) {\val{s}{end}};
\node[cell] (c6) at (151.5, -32) {$s$};
\node[none] (d1) at (31.5, -42) {};
\node[none] (d2) at (55.5, -42) {};
\node[none] (d3) at (79.5, -42) {};
\node[none] (d4) at (103.5, -42) {};
\node[none] (d5) at (127.5, -42) {};
\node[cell] (d6) at (151.5, -42) {$c_o$};
\node[none] (e1) at (31.5, -52) {};
\node[evicted] (e2) at (55.5, -52) {\val{x}{4}};
\node[cell] (e3) at (79.5, -52) {\val{x}{4}};
\node[none] (e4) at (103.5, -52) {free};
\node[none] (e5) at (127.5, -52) {};
\node[none] (e6) at (151.5, -52) {};
\node[anchor=east, inner sep=0pt] (in) at (18, -9) {slot 0};
\draw[ld] (in.east) ++(0.8, 0) -- (a1.west);
\draw[mv] (b1.east) -- ++(4, 0) |- (e2.west);
\draw[mv] ([yshift=-1.6mm] b3.east) -- ++(5.4, 0) |- (c4.west);
\draw[ld] (e3.east) -- ++(2.6, 0) |- ([yshift=1.6mm] b4.west);
\draw[mv] (a5.east) -- ++(4, 0) |- (d6.west);
\draw[mv] (23.5, -62) -- ++(7, 0) node[anchor=west, inner sep=1.5pt] {store};
\draw[ld] (45, -62) -- ++(7, 0) node[anchor=west, inner sep=1.5pt] {load};
\node[evicted, minimum width=6mm, minimum height=3.6mm] at (68.5, -62) {};
\node[anchor=west, inner sep=1.5pt] at (71.5, -62) {evicted: of the values in the registers, the one that is read furthest ahead};
\end{tikzpicture}
\caption{The full adder when the code generator has only two registers. The rows are the two registers, the output slots 3 and 4 and the spare slot 5 of \cref{fig:slots}. The columns show them after each instruction. Under each value, \emph{next} is the instruction that reads it next, and \emph{end} marks an output. The arrows are the five loads and stores of this code.}
\label{fig:evict}
\end{figure}

\emph{Registers.} Every value computed by an instruction is kept in an available register. Before the code is generated, a backward pass over all the instructions records the \emph{next} instruction that reads each operand. Outputs are stored to their slots at the end, so their next read is marked as \emph{end}. A free register is chosen when needed. If none is free, Belady's rule~\cite{belady} is used to evict the register whose value is read furthest ahead. This rule has been shown to need the fewest reloads for a known sequence of reads. An evicted value that is not in memory is first stored. If an output is evicted, it is written to its own slot (\cref{fig:slots}). Any other value goes to a spare slot, which is released when the value is no longer needed. The slots in use remain few and tend to stay in the first-level cache. An operand that is read for the last time releases its register, and the result can therefore take that register. This is register allocation in one linear scan~\cite{linearscan}. The lifetimes of the values are exact because the code has no branches. \Cref{ex:evict} works through the evictions using a scenario with just two available registers. \Cref{fig:evict} illustrates the example.

\begin{example}[Evictions on two registers]
\label{ex:evict}
The full adder has three inputs and two outputs. Slots 0 to 2 hold $a$, $b$ and $c$, slots 3 and 4 take the sum and the carry, and the slots from 5 on are spare (\cref{fig:slots}). The code of \cref{fig:code} needs three registers and AVX2 has 16, so no value is evicted and no spare slot is used. To see an eviction, suppose that the generator had only \code{ymm0} and \code{ymm1}. The backward pass finds that $a$ and $b$ are read by instructions 1 and 3, $c$ and $x$ by instructions 2 and 4, and $g$ and $p$ by instruction 5. The outputs $s$ and $c_o$ have the next read \emph{end}. \Cref{fig:evict} follows the generator through the five instructions. Instruction 1 loads $a$ into \code{ymm0}, and $x$ takes the free \code{ymm1}. Instruction 2 needs a register for $s$, and none is free. Beyond this instruction, $a$ is read next by instruction 3 and $x$ by instruction 4. The value read furthest ahead is thus $x$, and it is evicted. It is not in memory, so it is first stored to the spare slot 5. The instruction then reads $x$ from \code{ymm1} and writes $s$ to the same register. Instruction 3 is the last to read $a$, so $g$ takes \code{ymm0}. Instruction 4 needs $x$ in a register again. Now $g$ is read next by instruction 5 and $s$ only at the end, so $s$ is evicted. It is an output, so it goes straight to its own slot 3 and takes no spare slot. The value $x$ is loaded into \code{ymm1}. It is read here for the last time, so $p$ takes its register and slot 5 is free again. Instruction 5 leaves the carry in \code{ymm0}. At the end, only the carry is left to store, to slot 4. A copy of \tool{sim} with the number of registers set to two generates exactly this code, with these five loads and stores.
\end{example}

\emph{Other SIMD architectures.} The number of registers in different SIMD implementations varies. It is 16 for AVX2 (x86-64), 32 for AVX-512 (x86-64) and 24 for NEON (ARM64), where the calling convention leaves 24 of the 32 registers free to use. A slot has the size of a register, which is 64 bytes for AVX-512 and 16 bytes for NEON. The instructions of NEON do not take any operand from memory, and hence every value that is read from a slot is loaded first.

\subsection{Calling the code}
\label{sec:jit}

The code generator writes the bytes of the instructions into memory and executes them as a \textit{function} call. This function is generated at run time by the program for the given input circuit. This is formally termed \emph{just-in-time} (JIT) compilation~\cite{aycock}. A loop over the blocks (\cref{sec:layout}) calls the function once per block. The address of the slots is passed in the register \code{rdi} on x86-64. The function reads the inputs and writes the outputs to their respective slots. These slots were determined during code generation (\cref{sec:codegen}). \Cref{ex:jit} shows the whole mechanism on three gates, using a C program.\footnote{The file \href{https://github.com/srini229/sim_simd/blob/main/examples/jit_min.c}{\code{examples/jit_min.c}} of the repository demonstrates this on an x86-64 processor with AVX2.}

\begin{example}[A just-in-time compiler for three gates]
\label{ex:jit}
The function $f = (a \lor b) \land (c \lor d)$ has three gates, $x = a \lor b$, $y = c \lor d$ and $f = x \land y$. The program \href{https://github.com/srini229/sim_simd/blob/main/examples/jit_min.c}{\code{examples/jit_min.c}} compiles them at run time. The inputs $a$ to $d$ are in slots 0 to 3, and slot $i$ is the 32 bytes at \code{[rdi + 32*i]}. The result of each gate is kept in a register, so $x$, $y$ and $f$ are in \code{ymm0}, \code{ymm1} and \code{ymm2}. Only $f$ is stored, to slot 4. A gate whose first operand is an input first loads it into its register. Its second operand is read from a slot if it is an input, and from a register otherwise. In each instruction, the first two bytes are the prefix of a 256-bit AVX2 instruction and name the register of the first operand, and the third is the opcode. The fourth names the register of the result and the place of the second operand. The program then copies the bytes to fresh memory from \code{mmap}, makes this memory executable with \code{mprotect} and calls it once. It prints the code and the first word of every slot. The comments are added:
\begin{lstlisting}
$ gcc -O2 -o jit_min examples/jit_min.c && ./jit_min
36 bytes of code:
c5 fd 6f 47 00               ; vmovdqa 0x0(%rdi),%ymm0         load a
c5 fd eb 47 20               ; vpor    0x20(%rdi),%ymm0,%ymm0  x = a | b
c5 fd 6f 4f 40               ; vmovdqa 0x40(%rdi),%ymm1        load c
c5 f5 eb 4f 60               ; vpor    0x60(%rdi),%ymm1,%ymm1  y = c | d
c5 fd db d1                  ; vpand   %ymm1,%ymm0,%ymm2       f = x & y
c5 fd 7f 97 80 00 00 00      ; vmovdqa %ymm2,0x80(%rdi)        store f in slot 4
c5 f8 77 c3                  ; vzeroupper; ret
slot 0 word 0: aaaaaaaaaaaaaaaa
slot 1 word 0: cccccccccccccccc
slot 2 word 0: f0f0f0f0f0f0f0f0
slot 3 word 0: ff00ff00ff00ff00
slot 4 word 0: eee0eee0eee0eee0
\end{lstlisting}
Four inputs have 16 patterns, which fill lanes 0 to 15. The input words are periodic, so the other lanes repeat them, and the word of $f$ shows \hexw{eee0} four times. Only the first 16 lanes are real assignments, and \tool{sim} uses only those (\cref{sec:valid}). The zeros of \hexw{eee0} are in lanes 0 to 3, where $c = d = 0$, and in lanes 4, 8 and 12, where $a = b = 0$.
The six instructions are not part of the compiled program \code{jit_min}. The program formed them from its list of gates at run time. A different circuit would result in different code. These are practically all the steps in the just-in-time compilation of a circuit. The code generator of \tool{sim} follows the same scheme. The repository has the same function as a netlist in the file \code{orand.v}\footnotemark. For this file, \tool{sim} generates the same six instructions with a different set of registers. %
\end{example}
\footnotetext{\href{https://github.com/srini229/sim_simd/blob/main/examples/orand.v}{\code{https://github.com/srini229/sim_simd/blob/main/examples/orand.v}}}

\section{Choosing instructions}
\label{sec:isel}

The code generator needs a list of instructions, and the gates of the circuit might not have an exact equivalent in the available instruction set. Most synthesised circuits go through an and-inverter graph (AIG) stage, where every Boolean function is written using only two-input ANDs with inversions (\cref{sec:aig}). A similar AIG transformation of the input netlist could be used for choosing the instructions, with one instruction per node. It has the following drawback, though: an XOR requires three AIG nodes, and the sum of a full adder six (\cref{ex:fa-aig}). With one instruction per node, the code would spend three instructions where a single \code{vpxor} suffices. Moreover, three-input instructions cannot be used in this formulation, since every node has two inputs.

\tool{sim} therefore keeps the AIG but does not translate it node by node. It generates the instructions in two steps. First, any input is converted to an AIG, whether it is a gate-level netlist over some cell library or a set of clauses in conjunctive normal form (CNF). The gates of the input only describe the function of the circuit. They do not decide the instructions. Second, the instruction mapping starts from this graph. The instructions are chosen afresh by covering the graph with \emph{cuts}, so that one instruction can stand for several nodes, such as the three of an XOR. This is the method of lookup-table mappers for programmable logic~\cite{flowmap,prioritycuts}. A lookup table of $k$ inputs implements any function of $k$ variables. An instruction set, in contrast, implements only some of them, and the mapper has to know which.

\subsection{The graph}

\begin{figure}[H]
\centering
\begin{tikzpicture}[x=1mm, y=1mm, font=\sffamily\footnotesize]
\pic (S) at (0, 0) {fasum};
\pic (C) at (30, 0) {facarry};
\draw[aiginv] (S-6) -| (C-11);
\foreach \n/\t in {4/a \land \neg b, 6/\neg(a \oplus b) = \neg x, 7/c \land \neg x, 9/\neg(c \oplus x) = \neg s} \node[anchor=east, inner sep=1.5pt, font=\footnotesize] at ([xshift=-0.3mm] S-\n.west) {$\t$};
\foreach \n/\t in {5/\neg a \land b, 8/\neg c \land x} \node[anchor=west, inner sep=1.5pt, font=\footnotesize] at ([xshift=0.3mm] S-\n.east) {$\t$};
\node[anchor=east, inner sep=1.5pt, font=\footnotesize] at ([xshift=-0.3mm] C-11.west) {$c \land x = p$};
\foreach \n/\t in {10/a \land b = g, 12/\neg g \land \neg p = \neg c_o} \node[anchor=west, inner sep=1.5pt, font=\footnotesize] at ([xshift=0.3mm] C-\n.east) {$\t$};
\node[aignode] (l) at (48, 5) {$v$}; \node[anchor=west] at (53, 5) {AND node $v$};
\draw (44, -2) -- ++(8, 0); \node[anchor=west] at (53, -2) {edge};
\draw[aiginv] (44, -8) -- ++(8, 0); \node[anchor=west] at (53, -8) {inverted edge};
\end{tikzpicture}
\caption{The and-inverter graph of the full adder (\cref{ex:fa-aig}). The edges run upwards, from the inputs $a$, $b$ and $c$ to the two outputs. Beside each node is its function, in terms of the inputs and of the intermediate values $x$, $g$ and $p$ of \cref{ex:fa}. Nodes 4 to 6 implement the first XOR, nodes 7 to 9 the second, and nodes 10 to 12 the carry. Nodes 6, 9 and 12 hold the complements of $x$, $s$ and $c_o$.}
\label{fig:aig}
\end{figure}
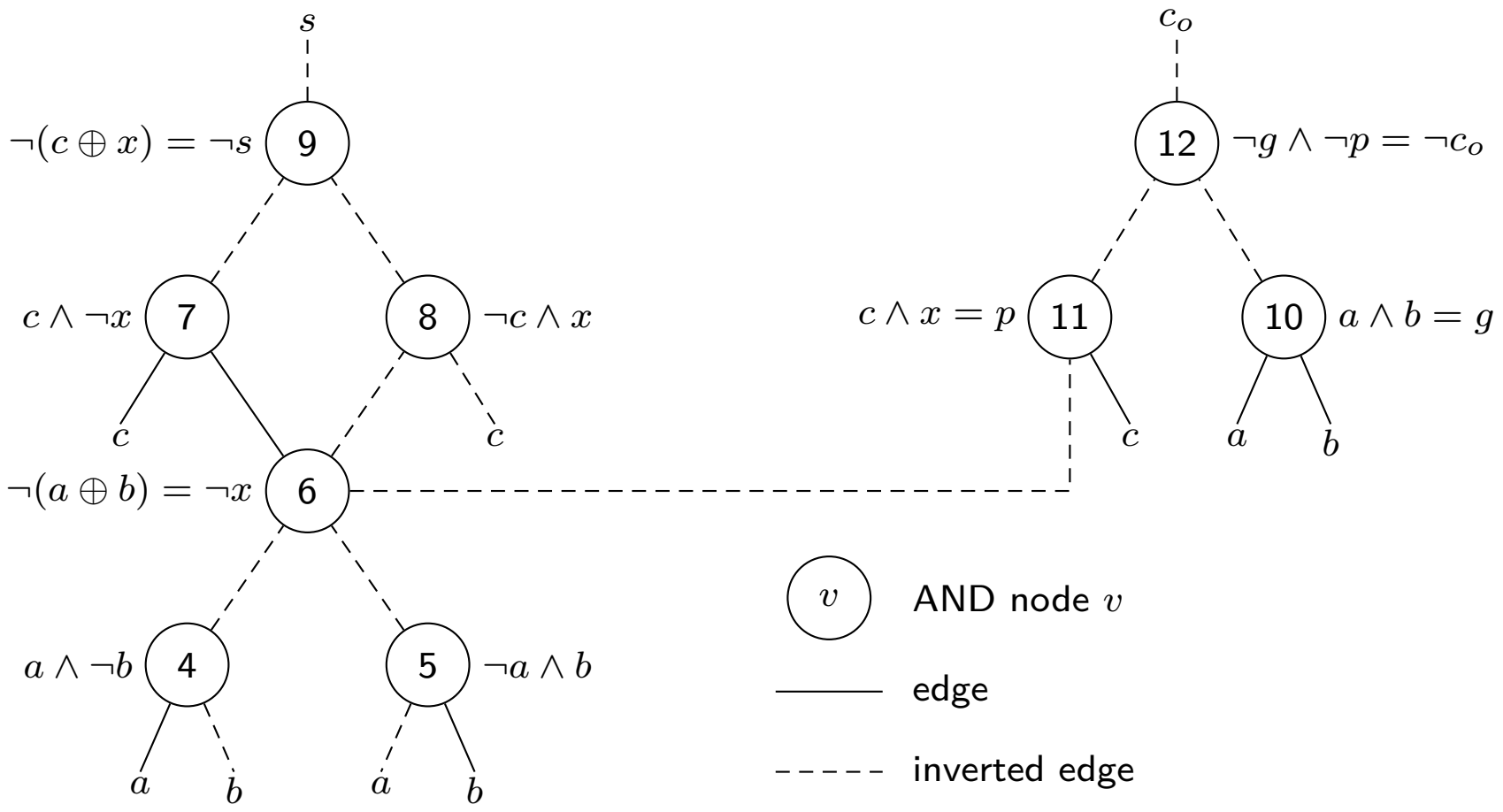

\tool{sim} builds an AIG from any input that it reads. For a gate-level Verilog netlist, it reads a cell library in genlib format. Each cell in the genlib is a line such as \code{GATE xor2 1 O=a^b;}, and each gate of the netlist is an instance such as \code{xor2 u1 (.a(a), .b(b), .O(x));}. The program takes the truth table of the cell's expression, for up to six inputs. It then builds each instance of the cell into the graph by Shannon expansion of that table. The library may hold any cells. They need not be instructions of the target, and the library \code{gates.genlib} of the repository holds just the six cells that its example netlists use. A circuit may also be given as clauses in CNF. The program then recovers each gate and its truth table from the clauses, and proceeds in the same way. While the graph is built, structural hashing~\cite{aig} keeps every node unique. A new node is made only if no node is already the AND of the same two literals. Logic that occurs twice in the input is therefore one set of nodes, and it is mapped to instructions only once. The instruction mapping of the following subsections starts from this graph of ANDs. \Cref{fig:aig} shows the AIG for the full adder.

\begin{example}[A cell built into the graph]
\label{ex:shannon}
The cell \code{xor2} above has the truth table $0110_2$, with $a$ as bit 0 of the row and $b$ as bit 1. Shannon expansion on $b$ splits the table in two. The half for $b = 0$ is $10_2$, which is $a$, and the half for $b = 1$ is $01_2$, which is $\neg a$. The cell thus becomes the multiplexer $b \mathbin{?} \neg a : a$, built as the three nodes $\neg(\neg(b \land \neg a) \land \neg(\neg b \land a))$.
In \code{fa5.v}, each of the two XOR cells becomes three nodes in this way, and the two ANDs and the OR become one node each. Its five gates are therefore the nine nodes of \cref{ex:fa-aig}. There, nodes 4 to 6 are the multiplexer $b \mathbin{?} \neg a : a$.
\end{example}

\subsection{Cuts and their functions}

An instruction can compute the value of a node from its fanins, but that is not the only choice. The node is also a function of values further down the graph, as far as the inputs of the circuit. If an instruction computes the node from such values, the nodes in between may not need to be computed explicitly. This is how one instruction covers several nodes. \Cref{ex:two-ways} works this out for the first XOR of the full adder.

\begin{figure}[htb]
\centering
\begin{tikzpicture}[x=1mm, y=1mm, font=\sffamily\footnotesize, faxor/.pic={
\node[aignode] (-4) at (0, 0) {4}; \node[aignode] (-5) at (18, 0) {5}; \node[aignode] (-6) at (9, 13) {6};
\draw (-4) -- ++(-3.5, -8) node[aigin, below] {$a$}; \draw[aiginv] (-4) -- ++(3.5, -8) node[aigin, below] {$b$};
\draw[aiginv] (-5) -- ++(-3.5, -8) node[aigin, below] {$a$}; \draw (-5) -- ++(3.5, -8) node[aigin, below] {$b$};
\draw[aiginv] (-4) -- (-6); \draw[aiginv] (-5) -- (-6); \draw[aiginv] (-6) -- ++(0, 8) node[aigin, above] {$x$};
}]
\foreach \p in {(0, 0), (18, 0), (9, 13)} \fill[aigcone] \p circle [radius=5.2];
\pic (A) at (0, 0) {faxor};
\node[anchor=north, align=center, inner sep=0pt] at (9, -15) {node 6 from nodes 4 and 5\\three instructions:\\\code{vpandn}, \code{vpandn}, \code{vpor}};
\begin{scope}[xshift=62mm]
\fill[aigcone] (-6.8, -4.8) -- (24.8, -4.8) -- (9, 20.5) -- cycle;
\pic (B) at (0, 0) {faxor};
\node[anchor=north, align=center, inner sep=0pt] at (9, -15) {node 6 from $a$ and $b$\\one instruction:\\\code{vpxor}};
\end{scope}
\end{tikzpicture}
\caption{Node 6 computed in two ways (\cref{ex:two-ways}). Each shaded group of nodes is one instruction. On the left, every node is computed from its fanins. On the right, node 6 is computed from the inputs, and nodes 4 and 5 need no instruction.}
\label{fig:two-ways}
\end{figure}
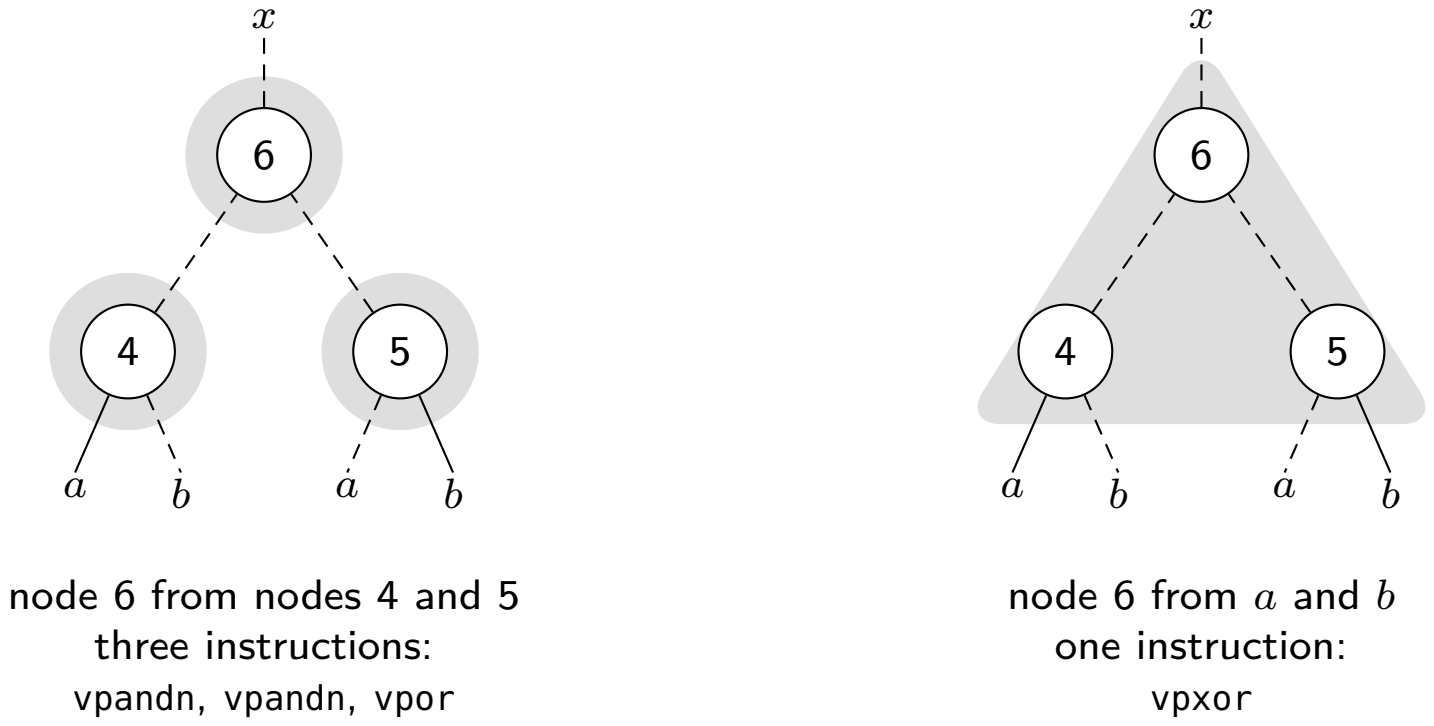

\begin{example}[Node 6 in two ways]
\label{ex:two-ways}
Node 6 of \cref{fig:aig} is the AND of the complements of nodes 4 and 5. Computed from these two, it is one instruction. Nodes 4 and 5 need one instruction each, and the three nodes cost three instructions. Now consider node 6 as a function of the inputs. Node 4 computes $a \land \lnot b$, node 5 computes $\lnot a \land b$, and node 6 therefore computes $\lnot(a \oplus b)$. A single \code{vpxor} computes $a \oplus b$ from the inputs, and the complement costs nothing (\cref{sec:lookup}). Nodes 4 and 5 are read by node 6 alone, so they are no longer computed, and the three nodes cost one instruction. \Cref{fig:two-ways} shows both ways. Nodes 7 to 9 are an XOR of the same form. Node by node, the nine nodes of the full adder cost nine instructions. When each node is computed from the best of its choices, they cost five (\cref{ex:cover}).
\end{example}

The two ways of \cref{ex:two-ways} differ only in the values that the instruction reads: nodes 4 and 5, or the inputs $a$ and $b$. The mapper needs every such set of values for every node, and the function of the node on each. It can then choose among them. Such a set is called a cut. Formally, a \emph{cut} of a node $v$ is a set of nodes, its \emph{leaves}, such that every path from an input to $v$ passes through a leaf. The values of the leaves therefore fix the value of $v$. The cut $\{v\}$ is trivial, and the two fanins of $v$ form a cut. If $c_1$ is a cut of one fanin and $c_2$ of the other, then $c_1 \cup c_2$ is a cut of $v$. Hence, the cuts of at most $k$ leaves are enumerated from the inputs upwards. When the cuts of the fanins are merged, those with more than $k$ leaves are discarded. Each cut is stored with the truth table of $v$ as a function of its leaves. The table has $2^k$ bits. It is computed from the tables of the fanins by one AND. An inverted edge first complements the table of its fanin. For $k \le 3$, a table is one byte. \tool{sim} keeps at most eight cuts per node.

\begin{example}[The cuts of the sum]
\label{ex:cuts}
In the full adder of \cref{ex:fa-aig}, node 4 is $a \land \neg b$ and node 5 is $\neg a \land b$. Each has one cut besides itself, $\{a, b\}$, with the tables $0010_2$ and $0100_2$. Node 6 $= \neg 4 \land \neg 5$ has the cut $\{4, 5\}$ of its fanins. Merging the cuts of its fanins also gives $\{a, b\}$. The table of node 6 on this cut is $\neg 0010_2 \land \neg 0100_2 = 1001_2$, the complement of the XOR. These two cuts are the ones shown in Figure~\ref{fig:two-ways}. Likewise, node 9 has the cuts $\{7, 8\}$ and $\{c, 6\}$ (\cref{fig:cuts}). On the second, its table is $0110_2$, the XOR of $c$ and node 6. When three leaves are allowed, it also has $\{a, b, c\}$, on which its table is $0110\,1001_2$, the complement of the sum. Each cut is one way of computing the node.
\begin{center}
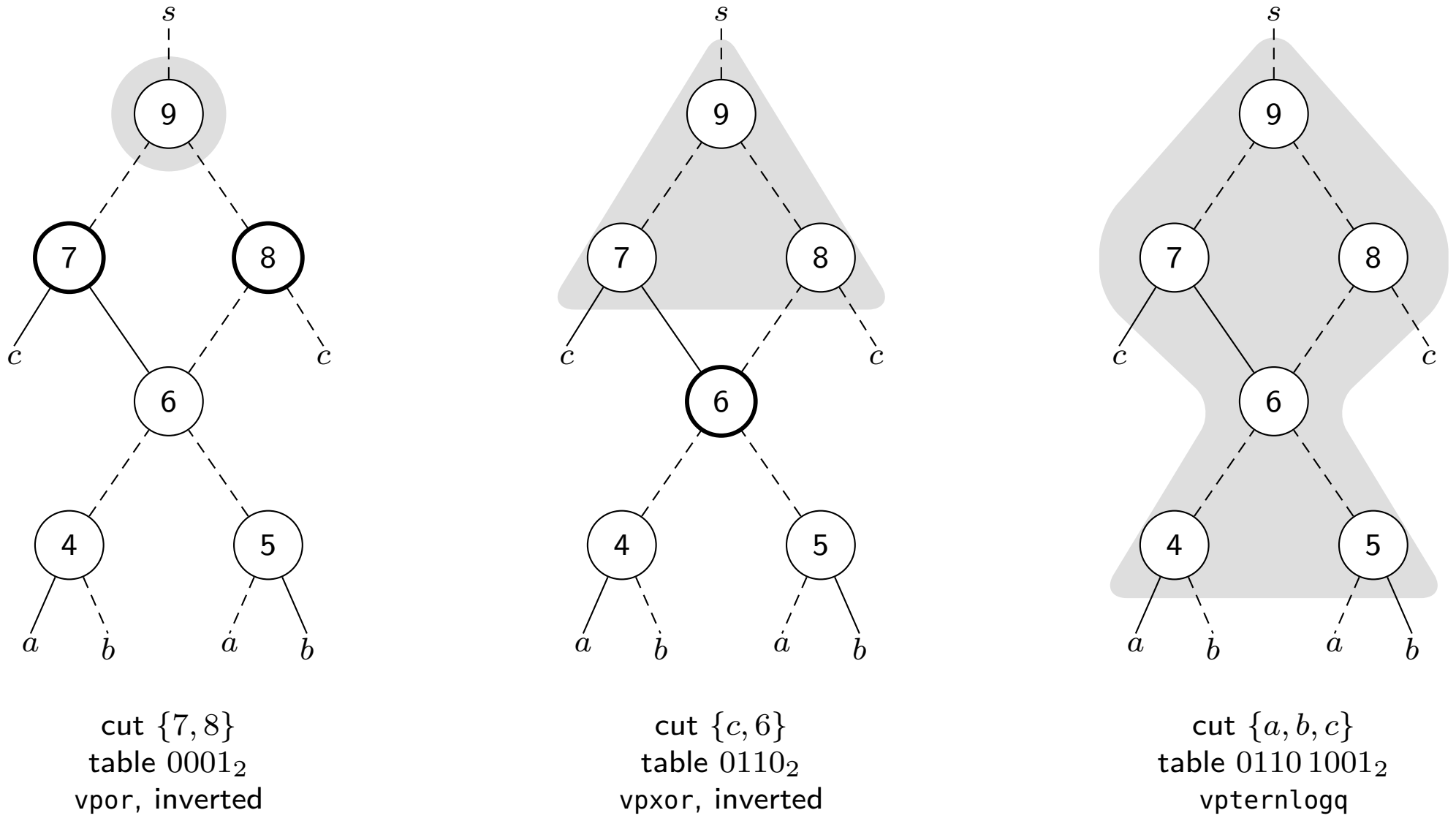

\begin{tikzpicture}[x=1mm, y=1mm, font=\sffamily\footnotesize]
\fill[aigcone] (9, 39) circle [radius=5.2];
\pic (A) at (0, 0) {fasum};
\node[aigleaf] at (A-7) {7}; \node[aigleaf] at (A-8) {8};
\node[anchor=north, align=center, inner sep=0pt] at (9, -15) {cut $\{7, 8\}$\\table $0001_2$\\\code{vpor}, inverted};
\begin{scope}[xshift=50mm]
\fill[aigcone] (-6.8, 21.3) -- (24.8, 21.3) -- (9, 47) -- cycle;
\pic (B) at (0, 0) {fasum};
\node[aigleaf] at (B-6) {6};
\node[anchor=north, align=center, inner sep=0pt] at (9, -15) {cut $\{c, 6\}$\\table $0110_2$\\\code{vpxor}, inverted};
\end{scope}
\begin{scope}[xshift=100mm]
\fill[aigcone] (-6.8, -4.8) -- (24.8, -4.8) -- (14.3, 12.5) -- (24.8, 22.5) -- (24.8, 29) -- (9, 47) -- (-6.8, 29) -- (-6.8, 22.5) -- (3.7, 12.5) -- cycle;
\pic (D) at (0, 0) {fasum};
\node[anchor=north, align=center, inner sep=0pt] at (9, -15) {cut $\{a, b, c\}$\\table $0110 \,1001_2$\\\code{vpternlogq}};
\end{scope}
\end{tikzpicture}
\captionof{figure}{Three cuts of node 9, the complement of the sum. The shaded nodes are those that the cut computes. A thick circle marks a leaf that is a node and not an input. Under each cut are the truth table of node 9 on its leaves and the instruction that the table gives (\cref{sec:lookup}). The word ``inverted'' marks a result in inverted form, whose register holds the complement (\cref{sec:lookup}). The second cut is in inverted form because its leaf 6 is. The third cut has three leaves. Of the x86 targets, only AVX-512 has an instruction for it.}
\label{fig:cuts}
\end{center}
\end{example}

\subsection{From truth table to instruction}
\label{sec:lookup}

For each underlying instruction set, a table indexed by truth table gives the instruction that computes it. It also gives the operand that each leaf takes. The table is filled by evaluating every instruction of \cref{tab:simd} on the exhaustive three-input patterns \hexw{aa}, \hexw{cc} and \hexw{f0}, in every order of its operands. These patterns are the input words of \cref{ex:fa-lanes}. Some functions cannot be mapped to an instruction, although their complement can be. Therefore, every result has an extra bit that indicates whether it is in true or inverted form. In \emph{true form}, the register holds the value of the node. In \emph{inverted form}, it holds the complement. When a result in inverted form is a leaf of a later cut, that leaf is complemented in the truth table of the cut before the look-up. Hence, the inversion does not need an instruction, except at an output of the circuit.

\emph{AVX2} uses cuts of two leaves and the four two-input instructions of \cref{tab:simd}. In true or inverted form, they compute ten functions, which are listed in \cref{tab:two}.

\begin{table}[H]
\centering
\small
\caption{The ten functions of two inputs that depend on both, as AVX2 computes them. Each instruction serves two tables: its own in true form, and the complement in inverted form.}
\label{tab:two}
\begin{tabular}{@{}lllll@{}}
\toprule
 & \multicolumn{2}{l}{true form} & \multicolumn{2}{l}{inverted form} \\
\cmidrule(lr){2-3}\cmidrule(l){4-5}
instruction & function & table & function & table \\
\midrule
\code{vpand} & $a \land b$ & $1000_2$ & $\neg(a \land b)$ & $0111_2$ \\
\code{vpor} & $a \lor b$ & $1110_2$ & $\neg(a \lor b)$ & $0001_2$ \\
\code{vpxor} & $a \oplus b$ & $0110_2$ & $\neg(a \oplus b)$ & $1001_2$ \\
\code{vpandn}, $b$ inverted & $a \land \neg b$ & $0010_2$ & $\neg a \lor b$ & $1101_2$ \\
\code{vpandn}, $a$ inverted & $\neg a \land b$ & $0100_2$ & $a \lor \neg b$ & $1011_2$ \\
\bottomrule
\end{tabular}
\end{table}

\emph{AVX-512} uses cuts of three leaves. Every function of three inputs is one \code{vpternlogq}. Every result is in true form, and the inversions on the edges of the graph are absorbed into the tables. However, \code{vpternlogq} overwrites one of its three inputs with its result. If that input is read again later, its value must first be saved by a copy to a free register, which costs one more instruction.

\emph{NEON} uses two-leaf cuts with \code{bic} and \code{orn} for the inverted inputs. It also uses three-leaf cuts whose function is a multiplexer $p \mathbin{?} q : r$ (\code{bsl}). The SHA3 extension adds $p \oplus q \oplus r$ (\code{eor3}) and $p \oplus (q \land \neg r)$ (\code{bcax}). Each of these instructions also serves the complement of its function, in inverted form. A three-leaf cut with any other function does not map to an instruction and must be covered by a smaller cut.

\begin{example}[Four look-ups]
\label{ex:lookup}
On two leaves, the patterns are \hexw{a} and \hexw{c}. The cut $\{a, b\}$ of node 4 has the table $0010_2 = \hexw{2}$, and $\hexw{a} \land \neg\hexw{c} = \hexw{2}$. The entry is \code{vpandn} for AVX2 (\cref{tab:two}) and \code{bic} for NEON. The same cut of node 6 has the table $1001_2 = \hexw{9}$, which no two-input instruction computes. Its complement is $\hexw{a} \oplus \hexw{c} = \hexw{6}$. The entry is therefore the XOR in inverted form, and the register holds $x = a \oplus b$. Node 9 has the table $0110_2$ on its cut $\{c, 6\}$. Node 6 is in inverted form, so leaf 6 is first complemented, which turns the table into $1001_2$. The entry is again the XOR in inverted form, and the register holds the sum. The cut $\{a, b, c\}$ of node 9 has the table \hexw{69}. For AVX-512, this is \code{vpternlogq} with the immediate \hexw{69}. For NEON with SHA3, its complement \hexw{96} is \code{eor3} in inverted form. AVX2 and the base NEON have no entry for it, and node 9 must be computed from a smaller cut.
\end{example}

\subsection{Choosing the cover}

Every AND node now has several cuts that map to instructions, and one of them must be chosen for each node. The chosen cuts form a \emph{cover} of the circuit, and the aim is a cover with as few instructions as possible. The choices interact. A cut computes the nodes between its leaves and its node, and these need no instruction of their own, unless another chosen cut reads one of them. On the other hand, a result that several cuts read is computed once, for all of them. Sometimes it is cheaper to compute a shared node once and reuse its result, and sometimes to compute it again inside each cut that needs it. \tool{sim} weighs the two by \emph{area flow}~\cite{areaflow}, a cost that is computed in one pass from the inputs upwards. The cost of every instruction is shared between the readers of its result. A shared result is thus cheap for each reader, but a wider cut that computes the node again may be cheaper still. \Cref{ex:cover} illustrates this cost on the full adder.

\begin{example}[The cover of the full adder]
\label{ex:cover}
Take the nine nodes of \cref{ex:fa-aig} and the two-leaf cuts of AVX2. Each node is given a cost, from the inputs upwards. An input has zero cost, since its value is already in a register or memory. Nodes 4 and 5 have only the cut $\{a, b\}$, and cost one instruction each.

Node 6 has two cuts. On $\{a, b\}$, it is one instruction on the inputs, which costs 1. On $\{4, 5\}$, it is one instruction, but it also needs nodes 4 and 5, which costs $1 + 1 + 1 = 3$. The \emph{cost} of a cut is therefore one instruction plus what its leaves cost. Node 6 takes the cheaper cut $\{a, b\}$.

Node 6 is read three times, by nodes 7, 8 and 11. Its one instruction serves all three, so each of them pays only a third of it. The number of times that a node $v$ is read, by other nodes or outputs, is $\mathit{refs}(v)$. The \emph{flow} of $v$ is the cost of its chosen cut divided by $\mathit{refs}(v)$. Node 6 has flow $\tfrac13$. From now on, a leaf adds its flow, not its cost, to the cost of a cut. %

Nodes 7, 8 and 11 have only the cut $\{c, 6\}$, and each costs $1 + 0 + \tfrac13 = \tfrac43$. Each is read once, so its flow is also $\tfrac43$. Node 9 has two cuts. On $\{c, 6\}$, the cost is $1 + \tfrac13 = \tfrac43$. On $\{7, 8\}$, it is $1 + \tfrac43 + \tfrac43 = \tfrac{11}3$. Node 9 takes $\{c, 6\}$. Node 10 has flow 1 on $\{a, b\}$. Node 12 has only the cut $\{10, 11\}$, with flow $1 + 1 + \tfrac43 = \tfrac{10}3$.

Every node now has a chosen cut, but a node needs an instruction only if a chosen cut reads it. These nodes are marked from the outputs downwards. The outputs read nodes 9 and 12. The cut of node 9 reads $c$ and node 6. The cut of node 12 reads nodes 10 and 11, and that of node 11 reads $c$ and node 6. The five marked nodes 6, 9, 10, 11 and 12 are the instructions, as \cref{fig:cover} shows. Nodes 4, 5, 7 and 8 are not marked, since no chosen cut reads them.
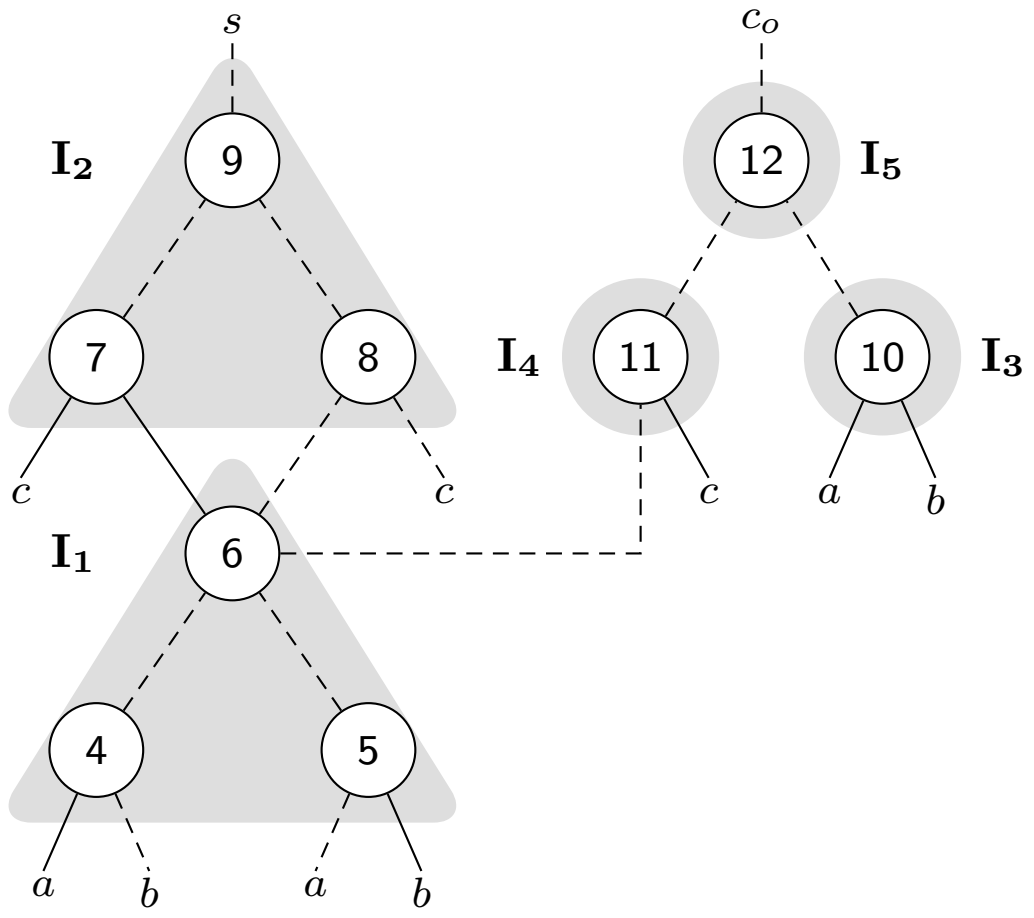
\begin{center}
\begin{tikzpicture}[x=1mm, y=1mm, font=\sffamily\footnotesize]
\fill[aigcone] (-6.8, -4.8) -- (24.8, -4.8) -- (9, 20.5) -- cycle;
\fill[aigcone] (-6.8, 21.3) -- (24.8, 21.3) -- (9, 47) -- cycle;
\foreach \p in {(36, 26), (52, 26), (44, 39)} \fill[aigcone] \p circle [radius=5.2];
\pic (S) at (0, 0) {fasum};
\pic (C) at (0, 0) {facarry};
\draw[aiginv] (S-6) -| (C-11);
\foreach \p/\t in {{(-1.5, 13)}/1, {(-1.5, 39)}/2, {(60, 26)}/3, {(28, 26)}/4, {(52, 39)}/5} \node[inner sep=0pt, font=\small] at \p {$\mathbf{I_{\t}}$};
\node[anchor=west, inner sep=0pt, font=\small] at (68, 22) {\renewcommand{\arraystretch}{1.25}\begin{tabular}{@{}clllc@{}}
\toprule
 & instruction & nodes & cut & flow \\
\midrule
$\mathbf{I_1}$ & \code{vpxor}, $x$ & 4, 5, 6 & $\{a, b\}$ & $\tfrac13$ \\
$\mathbf{I_2}$ & \code{vpxor}, $s$ & 7, 8, 9 & $\{c, 6\}$ & $\tfrac43$ \\
$\mathbf{I_3}$ & \code{vpand}, $g$ & 10 & $\{a, b\}$ & 1 \\
$\mathbf{I_4}$ & \code{vpand}, $p$ & 11 & $\{c, 6\}$ & $\tfrac43$ \\
$\mathbf{I_5}$ & \code{vpor}, $c_o$ & 12 & $\{10, 11\}$ & $\tfrac{10}{3}$ \\
\bottomrule
\end{tabular}};
\end{tikzpicture}
\captionof{figure}{The cover of the full adder with the two-input instructions of AVX2. Each shaded group of nodes is one instruction, and the label $\mathbf{I_i}$ beside it is row $i$ of the table. The nine nodes become the five gates of \cref{ex:fa}.}
\label{fig:cover}
\end{center}

The flows of the two outputs add up to $\tfrac43 + \tfrac{10}3 = \tfrac{14}3$, close to the five instructions of the cover. The flow is only an estimate, since it is computed before the cover is known. %
\end{example}

In general, the nodes are visited from the inputs upwards, so the flows of the leaves of a cut are known when the cut is costed. The flow of an input is 0. The cost of a cut $c$ and the flow of a node $v$ are
\[ \mathit{cost}(c) = 1 + \sum_{u \in c} \mathit{flow}(u), \qquad \mathit{flow}(v) = \frac{\min_c \mathit{cost}(c)}{\mathit{refs}(v)}, \]
where the minimum is over the cuts of $v$ that map to an instruction. The numerator counts the instructions, and the denominator counts the reuse. Each node takes its cut of least cost. Then, from the outputs downwards, the nodes that a chosen cut reads are marked. The marked nodes are the instructions, in topological order. \Cref{alg:cover} summarises the pass.\footnote{\tool{sim} lists the cover when the variable \code{SIM_CACHE_PLAN} is 2.}

\begin{algorithm}[htb]
\caption{Covering an AIG with instructions.}
\label{alg:cover}
\begin{algorithmic}[1]
\State $T \gets$ the target's table from truth tables to instructions
\For{each AND node $v$ that an output depends on, inputs first}
  \For{each pair of cuts $c_1$, $c_2$ of its fanins (or the fanins themselves)}
    \State $c \gets c_1 \cup c_2$; skip it if $|c| > k$
    \State $t \gets$ truth table of $v$ on $c$
    \State $t' \gets t$ with each leaf in inverted form complemented
    \If{$T[t']$ exists and $\mathit{cost}(c)$ is the least so far}
      \State $\mathit{best}(v) \gets c$, with $T[t']$
    \EndIf
  \EndFor
  \State $\mathit{flow}(v) \gets \mathit{cost}(\mathit{best}(v)) / \mathit{refs}(v)$
  \State keep the 8 cuts of least cost for $v$
\EndFor
\State mark the nodes of the outputs; from the last node to the first, mark the leaves of $\mathit{best}(v)$ of each marked $v$
\State output $\mathit{best}(v)$ for each marked node, inputs first
\end{algorithmic}
\end{algorithm}

The cover can only choose among the cuts of the graph that it is given, and the graph depends on how the circuit is described. The full adder given as two cells, a three-input XOR and a majority (\code{fa.v}\footnote{\href{https://github.com/srini229/sim_simd/blob/main/examples/fa.v}{\code{https://github.com/srini229/sim_simd/blob/main/examples/fa.v}}}), is an example. Shannon expansion (\cref{ex:shannon}) builds the majority as the multiplexer $c \mathbin{?} a \lor b : a \land b$. With AVX2, the sum is then two XORs, and the carry takes five more instructions: the AND and the OR of $a$ and $b$, one AND for each half of the multiplexer, and an OR. That is seven instructions, whereas the five gates of \cref{ex:fa} take five instructions (\cref{ex:cover}). The five gates share $a \oplus b$ between the sum and the carry.

\tutpart[Application: error analysis]{An application: the error of approximate circuits}
\label{part:error}

Exhaustive simulation is useful when a question concerns \emph{all} inputs and its answer has to be exact. The error analysis of approximate circuits is such a question. This part uses it to demonstrate the simulator of Part I. We define the error metrics and build a circuit that outputs the error of an approximate variant of a design. The metrics are then computed on bit-slices. Finally, we measure the simulator on two sets of benchmarks.

\section[Approximate circuits]{Approximate circuits and their error}
\label{sec:error}

An approximate circuit trades accuracy for area, delay or energy~\cite{han,mittal}. The error of an approximate circuit has to be quantified to decide where it can be used. Error metrics quantify it. They are defined over all $2^n$ assignments of the $n$ inputs of the circuit. Three ways of obtaining them are in use. Random simulation estimates them. However, it gives no guarantee on a worst case that only one input in $2^{32}$ may reach. Formal methods compute them exactly from a symbolic representation, with binary decision diagrams, satisfiability solvers or model counters~\cite{macaco,vasicek,vacsem,mcac}. Their cost depends on the structure of the circuit and is hard to predict. Exhaustive simulation computes them exactly by brute force. Its cost is known in advance, namely $2^n$ evaluations of every gate. For this reason, it is usually abandoned beyond about twenty inputs when run time is limited to a few minutes. With the simulator of Part I, it reaches 32 inputs in seconds.

\subsection{Error metrics}
\label{sec:metrics-def}

An approximate circuit $\tilde C$ replaces an exact circuit $C$ with $n$ inputs and $W_o$ outputs. The outputs are read as an unsigned integer. For an input $x$, the error is the signed difference $e(x) = C(x) - \tilde C(x)$, and $|e(x)|$ is the \emph{error distance}. Over the $N = 2^n$ inputs, the usual metrics~\cite{liang,vasicek} are the error rate (ER), the mean error distance (MED), the mean squared error (MSE) and the worst-case error (WCE). The error rate is the probability that the approximate circuit errs. The four metrics are defined as follows:
\begin{align*}
\ER &= \frac{|\{x : e(x) \neq 0\}|}{N}, & \MED &= \frac{1}{N}\sum_x |e(x)|, \\
\MSE &= \frac{1}{N}\sum_x e(x)^2, & \WCE &= \max_x |e(x)|.
\end{align*}
The probability of the worst-case error (PWCE) is the fraction of inputs whose error distance equals the WCE: $\PWCE = |\{x : |e(x)| = \WCE\}|/N$. One way to evaluate these metrics is to compute the error of every input. Besides the WCE, they then require four integers: the number of inputs with a non-zero error, $\sum |e|$, $\sum e^2$ and the number of inputs at the WCE. %

\begin{example}[Four inputs]
\label{ex:four}
Suppose that a circuit has two inputs and that its errors on the four assignments are $0$, $1$, $-2$ and $0$. Two assignments err, so $\ER = 2/4$. The error distances are 0, 1, 2 and 0. Hence $\MED = 3/4$, $\MSE = (1 + 4)/4 = 5/4$ and $\WCE = 2$. One assignment reaches the worst case, so $\PWCE = 1/4$. The four measured integers are 2, 3, 5 and 1.
\end{example}

\begin{table}[htb]
\centering
\small
\caption{Error metrics of an approximate circuit over its $N = 2^n$ inputs, and what each is computed from. The program computes those above the line.}
\label{tab:metrics}
\setlength{\tabcolsep}{5pt}
\begin{tabular}{@{}lll@{}}
\toprule
Metric & Definition & Computed from \\
\midrule
Error rate, ER & $|\{x : e(x) \neq 0\}| / N$ & a count of non-zero errors \\
Mean error distance, MED & $\frac{1}{N}\sum_x |e(x)|$ & $\sum |e|$ \\
Mean squared error, MSE & $\frac{1}{N}\sum_x e(x)^2$ & $\sum e^2$ \\
Worst-case error, WCE & $\max_x |e(x)|$ & a maximum \\
Its probability, PWCE & $|\{x : |e(x)| = \WCE\}| / N$ & a count of inputs at the WCE \\
\midrule
Normalised MED & $\MED / \max_x C(x)$ & $\sum |e|$ \\
Mean error (bias) & $\frac{1}{N}\sum_x e(x)$ & $\sum |e|$, by the sign of $e$ \\
Variance of the error & $\MSE - \bigl(\frac{1}{N}\sum_x e(x)\bigr)^2$ & the same, and $\sum e^2$ \\
Mean relative error distance & $\frac{1}{N}\sum_x |e(x)| / C(x)$ & $e$ and $C$ together \\
Mean Hamming distance & $\frac{1}{N}\sum_x \mathrm{ones}(C(x) \oplus \tilde C(x))$ & the outputs, bit by bit \\
\bottomrule
\end{tabular}
\end{table}

There are other metrics in use, which are functions of the same quantities or are closely related to them (\cref{tab:metrics}). The normalised mean error distance divides the MED by the largest output value. The mean error, or bias, and the variance of the error need the sign of $e$. The mean relative error distance divides each error distance by the exact result. Finally, the Hamming distance counts the output bits that differ instead of subtracting the outputs. \Cref{sec:abs} computes the first five metrics. \Cref{sec:other} discusses what the others would require.

\subsection{Exact error analysis}

MACACO~\cite{macaco} posed error analysis as a question about a \emph{miter}. A miter is a circuit built from the exact circuit, the approximate circuit and a comparison. MACACO answered the question with decision diagrams and satisfiability solvers. The survey of Va\v{s}\'{\i}\v{c}ek~\cite{vasicek} covers the formal methods since then. Two recent tools compute the metrics by model counting. VACSEM~\cite{vacsem} computes the ER and the MED. MCAC~\cite{mcac} computes the ER, the MED, the MSE, the WCE and the PWCE, as well as the distribution of the error, from a single miter. In \cref{sec:results}, we use the benchmark set of VACSEM, and we check our counts against those of VACSEM.

\subsection{The running examples}
\label{sec:metrics}

We use two pairs of adders that are small enough to follow by hand.

\begin{example}[The approximate 3-bit adder]
\label{ex:add3}
The exact circuit adds $a = a_2a_1a_0$ and $b = b_2b_1b_0$ into four bits $s_3s_2s_1s_0$. The approximate circuit is a lower-part OR adder~\cite{loa}, with sum bits $s'_3s'_2s'_1s'_0$. \Cref{tab:add3fn} compares the two side by side. In the approximate adder, bits 0 and 1 are ORs, with no carry between them. Its carry into bit 2 is $a_1 \land b_1$, and bits 2 and 3 are a full adder, as in the exact adder.
\begin{center}
\small
\captionof{table}{The sum bits of the exact and the approximate 3-bit adder. $c_0$ and $c_1$ are the carries into bits 1 and 2.}
\label{tab:add3fn}
\begin{tabular}{@{}ll@{}}
\toprule
Exact & Approximate \\
\midrule
$s_0 = a_0 \oplus b_0$ & $s'_0 = a_0 \lor b_0$ \\
$c_0 = a_0 \land b_0$ & -- \\
$s_1 = a_1 \oplus b_1 \oplus c_0$ & $s'_1 = a_1 \lor b_1$ \\
$c_1 = (a_1 \land b_1) \lor (c_0 \land (a_1 \oplus b_1))$ & $c'_1 = a_1 \land b_1$ \\
$s_2 = a_2 \oplus b_2 \oplus c_1$ & $s'_2 = a_2 \oplus b_2 \oplus c'_1$ \\
$s_3 = (a_2 \land b_2) \lor (c_1 \land (a_2 \oplus b_2))$ & $s'_3 = (a_2 \land b_2) \lor (c'_1 \land (a_2 \oplus b_2))$ \\
\bottomrule
\end{tabular}
\end{center}

\Cref{tab:add3} gives the error of each of the 64 inputs. For $a = b = 2$, the exact sum is $4 = 0100_2$. The approximate sum has $s'_1 = 1$ and a carry into bit 2, so it is $0110_2 = 6$ and $e = -2$. For $a = b = 1$, the exact sum 2 has a carry out of bit 0. The approximate adder drops this carry, so it gives 1 and $e = 1$. The error depends only on the low two bits of $a$ and $b$, since bit 2 is the same full adder in both circuits. The error is thus $e = a_0 b_0 - 2 a_1 b_1$. By counting, 36 inputs have $e = 0$, 12 have $e = 1$, 4 have $e = -1$ and 12 have $e = -2$. Hence 28 inputs err, $\sum |e| = 12 + 4 + 2 \cdot 12 = 40$ and $\sum e^2 = 12 + 4 + 4 \cdot 12 = 64$. The WCE is 2 and is reached by 12 inputs. The metrics are therefore
\begin{gather*} \ER = \tfrac{28}{64}, \quad \MED = \tfrac{40}{64}, \quad \MSE = 1, \quad \WCE = 2, \quad \PWCE = \tfrac{12}{64}. \end{gather*}
\begin{center}
\small
\captionof{table}{The error $e = C - \tilde C$ of the approximate 3-bit adder on its 64 inputs.}
\label{tab:add3}
\begin{tabular}{@{}c|rrrrrrrr@{}}
\toprule
$b \backslash a$ & 0 & 1 & 2 & 3 & 4 & 5 & 6 & 7 \\
\midrule
0 & 0 & 0 & 0 & 0 & 0 & 0 & 0 & 0 \\
1 & 0 & 1 & 0 & 1 & 0 & 1 & 0 & 1 \\
2 & 0 & 0 & $-2$ & $-2$ & 0 & 0 & $-2$ & $-2$ \\
3 & 0 & 1 & $-2$ & $-1$ & 0 & 1 & $-2$ & $-1$ \\
4 & 0 & 0 & 0 & 0 & 0 & 0 & 0 & 0 \\
5 & 0 & 1 & 0 & 1 & 0 & 1 & 0 & 1 \\
6 & 0 & 0 & $-2$ & $-2$ & 0 & 0 & $-2$ & $-2$ \\
7 & 0 & 1 & $-2$ & $-1$ & 0 & 1 & $-2$ & $-1$ \\
\bottomrule
\end{tabular}
\end{center}
\end{example}

\begin{example}[The approximate 4-bit adder]
\label{ex:add4}
The 4-bit version ORs the three low bits, takes $a_2 \land b_2$ as the carry into bit 3, and adds bit 3 exactly. Over its 256 inputs, the error takes eight values:
\begin{center}
\small
\setlength{\tabcolsep}{4pt}
\begin{tabular}{@{}lrrrrrrrr@{}}
\toprule
$e$ & $-4$ & $-3$ & $-2$ & $-1$ & 0 & 1 & 2 & 3 \\
inputs & 36 & 12 & 12 & 4 & 108 & 36 & 36 & 12 \\
\bottomrule
\end{tabular}
\end{center}
Hence 148 inputs err, $\sum |e| = 352$ and $\sum e^2 = 1024$. The WCE is 4 and is reached by 36 inputs.
\end{example}

\begin{figure}[htb]
\begin{wide}
\centering
\begin{tikzpicture}[node distance=8mm and 2.8mm, box/.style={draw, rounded corners, align=center, font=\sffamily\footnotesize, minimum height=10mm, text width=18.4mm}, >=Stealth]
\node[box] (miter) {1. Error miter of $C$ and $\tilde C$};
\node[box, right=of miter] (rec) {2. Gates, fanins first};
\node[box, right=of rec] (sel) {3. Instructions chosen for the gates};
\node[box, right=of sel] (gen) {4. Machine code, values in registers};
\node[box, right=of gen] (lay) {5. Inputs: lanes, words, blocks};
\node[box, right=of lay] (run) {6. Code run on the block};
\node[box, below=of run] (abs) {7. $|e|$ bit-sliced};
\node[box, left=of abs] (cnt) {8. Counts by \code{popcount}};
\node[box, left=of cnt] (wce) {9. Largest $|e|$ and its lanes};
\node[box, left=of wce] (print) {10. Four exact integers, five metrics};
\draw[->] (miter) -- (rec); \draw[->] (rec) -- (sel); \draw[->] (sel) -- (gen); \draw[->] (gen) -- (lay); \draw[->] (lay) -- (run); \draw[->] (run) -- (abs); \draw[->] (abs) -- (cnt); \draw[->] (cnt) -- (wce); \draw[->] (wce) -- (print);
\draw[->, dashed] (wce.north) -- ++(0,4mm) -| node[pos=0.25, above, inner sep=1.5pt, font=\sffamily\footnotesize] {next block} (lay.south);
\end{tikzpicture}
\caption{The steps of a run. Steps 1--4 run once. Steps 5--9 run once for each block of 128, 256 or 512 assignments, which is $2^n/256$ times with AVX2. Step 10 runs at the end.}
\label{fig:steps}
\end{wide}
\end{figure}
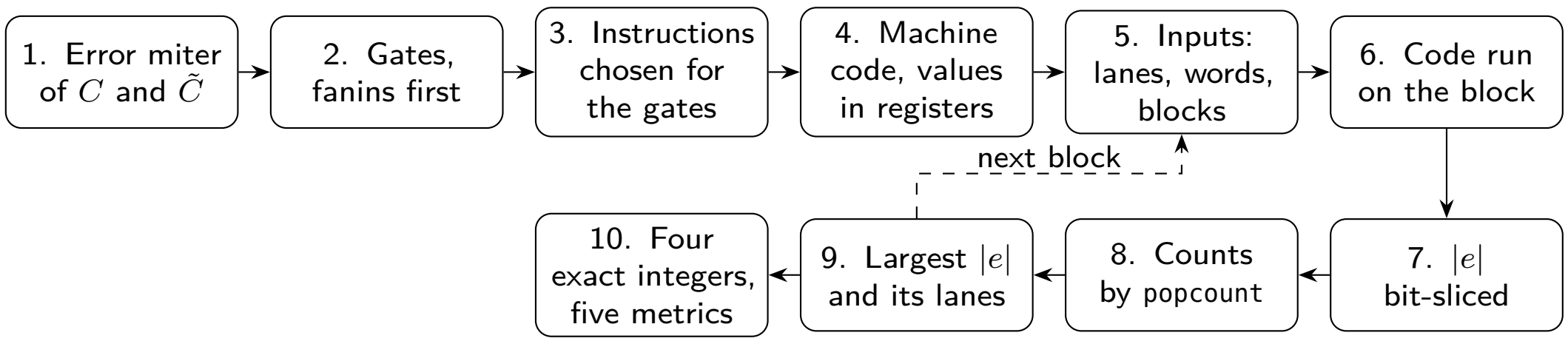

The 3-bit pair has $2^6 = 64$ assignments, which is exactly one 64-bit word. The 4-bit pair has $2^8 = 256$, which is exactly one AVX2 register (\cref{ex:add3-lanes,ex:add4-lanes}). Everything that follows can therefore be checked on a single word or a single register. \Cref{fig:steps} shows the steps of a run. Steps 2 to 6 are the simulator of Part I. The following sections add step 1, the miter, and steps 7 to 10, the metrics.

\section{The error miter}
\label{sec:miter}

\tool{sim} reads the error from an \emph{error miter}. This is a single circuit that contains both $C$ and $\tilde C$ on shared inputs, and a subtractor whose outputs are the bits of $e = C - \tilde C$ in two's complement, the last of them being the sign. Simulating the miter on all inputs thus gives $e$ on all inputs. The script \code{miter.py}\footnote{\href{https://github.com/srini229/sim_simd/blob/main/miter.py}{https://github.com/srini229/sim\_simd/blob/main/miter.py}} of the repository builds the miter from the two circuits with ABC~\cite{abc}, which also synthesises it~\cite{fraig,rewrite}. Approximate circuits are often derived from exact ones, so synthesis merges much of the logic that the two circuits share, and a smaller miter makes every later step faster. %

An input that no error bit depends on is \emph{free}. Every value of $e$ then occurs as many times with the input set 0 as with 1. The $f$ free inputs are left out of the enumeration, and every count is multiplied by $2^f$. Each free input halves the number of assignments to enumerate, and one pass over the graph finds all free inputs.

\section[Bit-sliced metrics]{Computing the metrics on bit-slices}
\label{sec:abs}

After the gates of a block have been evaluated, the error bits are $K$ vectors $e_0, \dots, e_{K-1}$. Vector $e_i$ holds bit $i$ of $e$ in every lane, and $s = e_{K-1}$ holds the sign. Reading the error of each lane one by one from these vectors and accumulating it would be slow. We therefore compute the metrics on the slices. All lanes are processed at once. The steps below are shown for one block. They are repeated for every block, and the results of the blocks are combined at the end.

\begin{example}[Eight lanes]
\label{ex:eight}
Take eight lanes of the 4-bit pair of \cref{ex:add4} whose errors are $0, 1, 2, 3, -1, -2, -3, -4$. The error has six bits, $e_0$ to $e_5$, and $s = e_5$. For these values, $e_2$ to $e_5$ are all equal to the sign, so only $e_0$, $e_1$ and $s$ are shown. Each column is a lane:
\begin{center}
\small
\setlength{\tabcolsep}{5pt}
\begin{tabular}{@{}l*{8}{r}@{}}
\toprule
lane & 0 & 1 & 2 & 3 & 4 & 5 & 6 & 7 \\
\midrule
$e$ & 0 & 1 & 2 & 3 & $-1$ & $-2$ & $-3$ & $-4$ \\
\midrule
$e_0$ & 0 & 1 & 0 & 1 & 1 & 0 & 1 & 0 \\
$e_1$ & 0 & 0 & 1 & 1 & 1 & 1 & 0 & 0 \\
$s$ & 0 & 0 & 0 & 0 & 1 & 1 & 1 & 1 \\
\bottomrule
\end{tabular}
\end{center}
\end{example}

\subsection{The validity mask}
\label{sec:valid}

A mask, \code{valid}, selects the lanes that hold a real assignment. It has ones in those lanes and zeros elsewhere. It is therefore all ones, except when a circuit has fewer assignments than a block has lanes. Every count that follows is taken over the valid lanes.

\begin{example}[Sixteen assignments in a 256-bit register]
\label{ex:valid}
Consider the 16 assignments of a circuit with four inputs. They occupy lanes 0 to 15 of word 0. The mask is therefore \hexw{000000000000ffff} in word 0 (64 bits) and zero in the other three words. The gates are still evaluated on all 256 lanes. %
\end{example}

\subsection{The absolute value}

The absolute value of an error $e$ in two's complement is
\[ |e| = (e \oplus s) + s, \]
where the sign bit $s$ is 0 or 1 in each lane. For $e \ge 0$ nothing changes. For $e < 0$ the bits are inverted and 1 is added. Let $x = (e \oplus s) \land \mathit{valid}$. This is $e$ with its bits inverted in the lanes where $s = 1$, restricted to the valid lanes. The sign $s$ is then added to $x$ as the carry into bit 0. At each position $i$, a half adder gives the sum and the carry. If $c$ is the carry into position $i$, the sum is $x_i \oplus c$, and the carry into the next position is $x_i \land c$. A ripple-carry adder of half adders, with the carry rippling from bit 0 to bit $K-1$, thus computes $|e|$:
\begin{align*}
c &\gets s \land \mathit{valid} \\
x &\gets (e \oplus s) \land \mathit{valid} \\
\text{for } i &= 0, \dots, K-1: \\
& \quad a_i = x_i \oplus c \\
& \quad c \gets c \land x_i
\end{align*}
After the loop, $a_i$ holds bit $i$ of $|e|$ in every lane. Other adders are faster in hardware, but they need more instructions than the ripple. With $x$, the ripple takes about $4K$ operations on each 64-bit word, against the thousands of instructions of the gates, so it adds little to the run time.

\begin{example}[The absolute value of eight lanes]
\label{ex:eight-abs}
For the lanes of \cref{ex:eight}, the steps are
\begin{center}
\small
\setlength{\tabcolsep}{5pt}
\begin{tabular}{@{}l*{8}{r}@{}}
\toprule
lane & 0 & 1 & 2 & 3 & 4 & 5 & 6 & 7 \\
\midrule
$c = s$ & 0 & 0 & 0 & 0 & 1 & 1 & 1 & 1 \\
\midrule
$x_0 = e_0 \oplus s$ & 0 & 1 & 0 & 1 & 0 & 1 & 0 & 1 \\
$a_0 = x_0 \oplus c$ & 0 & 1 & 0 & 1 & 1 & 0 & 1 & 0 \\
$c \gets c \land x_0$ & 0 & 0 & 0 & 0 & 0 & 1 & 0 & 1 \\
\midrule
$x_1 = e_1 \oplus s$ & 0 & 0 & 1 & 1 & 0 & 0 & 1 & 1 \\
$a_1 = x_1 \oplus c$ & 0 & 0 & 1 & 1 & 0 & 1 & 1 & 0 \\
$c \gets c \land x_1$ & 0 & 0 & 0 & 0 & 0 & 0 & 0 & 1 \\
\midrule
$x_2 = e_2 \oplus s$ & 0 & 0 & 0 & 0 & 0 & 0 & 0 & 0 \\
$a_2 = x_2 \oplus c$ & 0 & 0 & 0 & 0 & 0 & 0 & 0 & 1 \\
\midrule
$|e|$ & 0 & 1 & 2 & 3 & 1 & 2 & 3 & 4 \\
\bottomrule
\end{tabular}
\end{center}
\end{example}

\subsection{Counts and sums}
\label{sec:counts}

Let $a_{i\ell}$ be bit $\ell$ of $a_i$, which is bit $i$ of $|e|$ in lane $\ell$. Here, $\ell$ runs over all $64W$ lanes of the block, and not only over those of one word. If lane $\ell$ holds the assignment $x$, then $|e(x)| = \sum_i 2^i a_{i\ell}$, and hence $|e(x)|^2 = \sum_{i,j} 2^{i+j} a_{i\ell}\, a_{j\ell}$. Summing over the assignments $x$ of the block gives
\begin{align*}
\sum_x |e(x)| &= \sum_i 2^i \sum_\ell a_{i\ell}, \\
\sum_x e(x)^2 &= \sum_i 4^i \sum_\ell a_{i\ell} + \sum_{i < j} 2^{i+j+1} \sum_\ell a_{i\ell}\, a_{j\ell}.
\end{align*}
The inner sum $\sum_\ell a_{i\ell}$ adds the zeros and ones of $a_i$, so it is the number of ones of $a_i$. A population count (\code{popcnt}) instruction on each 64-bit word gives it. Likewise, $\sum_\ell a_{i\ell}\, a_{j\ell}$ is the population count of $a_i \land a_j$. The counts of all blocks are added up, and the weighted sums are formed in integers of arbitrary precision. The sums are therefore exact for any width of $e$.

The MSE is the most expensive metric, since it needs $K(K-1)/2$ pair counts per block on top of the $K$ counts of the MED. A block in which no lane errs would only add zeros, so it is skipped. Near-exact circuits have many such blocks. %

\begin{example}[The sums of eight lanes]
\label{ex:eight-sums}
In \cref{ex:eight-abs}, $a_0$ has ones in lanes 1, 3, 4 and 6, so $\sum_\ell a_{0\ell} = 4$. Likewise $\sum_\ell a_{1\ell} = 4$, from lanes 2, 3, 5 and 6, and $\sum_\ell a_{2\ell} = 1$, from lane 7. $a_0 \land a_1$ has ones in lanes 3 and 6, where $|e| = 3$, so $\sum_\ell a_{0\ell}\, a_{1\ell} = 2$. The other pairs have no ones. Then
\[ \textstyle\sum |e| = 4 + 2 \cdot 4 + 4 \cdot 1 = 16, \quad \sum e^2 = 4 + 4 \cdot 4 + 16 \cdot 1 + 2^{0+1+1} \cdot 2 = 44, \]
which are $0 + 1 + 2 + 3 + 1 + 2 + 3 + 4$ and $0 + 1 + 4 + 9 + 1 + 4 + 9 + 16$, taken lane by lane. Lanes 3 and 6 show why the pairs are needed. Without them, each $|e| = 3$ would count as $1 + 4 = 5$ in place of 9.
\end{example}

\subsection{The worst case and its count}
\label{sec:wce}

The largest $|e|$ of a block and the lanes that reach it are found from the most significant bit to the least. We start with $m = 0$ and with $T = (e_0 \lor \dots \lor e_{K-1}) \land \mathit{valid}$, the lanes that have a non-zero error, whose population count also gives the ER. We then visit each position $i$ that has a one in the block, from the highest downwards. If $T \land a_i$ has a one, some remaining lane has bit $i$ set, and so does the maximum. In that case, we set $T \gets T \land a_i$ and add $2^i$ to $m$. Otherwise, both are left unchanged. At the end, $m$ is the largest $|e|$ of the block, and the ones of $T$ are the lanes with exactly that value. Across blocks, a larger $m$ replaces the WCE and resets its count. An equal $m$ adds to the count. The totals of several threads (\cref{sec:threads}) are merged by the same rule.

\begin{example}[The worst case of eight lanes]
\label{ex:eight-wce}
For the lanes of \cref{ex:eight-abs}, the positions with a one are 2, 1 and 0. The steps are
\begin{center}
\small
\setlength{\tabcolsep}{5pt}
\begin{tabular}{@{}l*{8}{r}r@{}}
\toprule
lane & 0 & 1 & 2 & 3 & 4 & 5 & 6 & 7 & $m$ \\
\midrule
$T$, the lanes that err & 0 & 1 & 1 & 1 & 1 & 1 & 1 & 1 & 0 \\
\midrule
$a_2$ & 0 & 0 & 0 & 0 & 0 & 0 & 0 & 1 &  \\
$T \gets T \land a_2$ & 0 & 0 & 0 & 0 & 0 & 0 & 0 & 1 & 4 \\
\midrule
$a_1$ & 0 & 0 & 1 & 1 & 0 & 1 & 1 & 0 &  \\
$T \land a_1$ & 0 & 0 & 0 & 0 & 0 & 0 & 0 & 0 & 4 \\
\midrule
$a_0$ & 0 & 1 & 0 & 1 & 1 & 0 & 1 & 0 &  \\
$T \land a_0$ & 0 & 0 & 0 & 0 & 0 & 0 & 0 & 0 & 4 \\
\bottomrule
\end{tabular}
\end{center}
At $i = 2$, $T \land a_2$ has a one, in lane 7, so $T$ becomes lane 7 and $m = 4$. At $i = 1$ and $i = 0$, $T \land a_i$ is zero, and nothing changes. The worst case of these lanes is thus 4.

Only the first step changes $T$ here. Both kinds of step occur in a made-up case, in which the absolute errors of the eight lanes are 0, 1, 2, 3, 5, 2, 4 and 5:
\begin{center}
\small
\setlength{\tabcolsep}{5pt}
\begin{tabular}{@{}l*{8}{r}r@{}}
\toprule
lane & 0 & 1 & 2 & 3 & 4 & 5 & 6 & 7 & $m$ \\
\midrule
$|e|$ & 0 & 1 & 2 & 3 & 5 & 2 & 4 & 5 &  \\
\midrule
$T$, the lanes that err & 0 & 1 & 1 & 1 & 1 & 1 & 1 & 1 & 0 \\
\midrule
$a_2$ & 0 & 0 & 0 & 0 & 1 & 0 & 1 & 1 &  \\
$T \gets T \land a_2$ & 0 & 0 & 0 & 0 & 1 & 0 & 1 & 1 & 4 \\
\midrule
$a_1$ & 0 & 0 & 1 & 1 & 0 & 1 & 0 & 0 &  \\
$T \land a_1$ & 0 & 0 & 0 & 0 & 0 & 0 & 0 & 0 & 4 \\
\midrule
$a_0$ & 0 & 1 & 0 & 1 & 1 & 0 & 0 & 1 &  \\
$T \gets T \land a_0$ & 0 & 0 & 0 & 0 & 1 & 0 & 0 & 1 & 5 \\
\bottomrule
\end{tabular}
\end{center}
At $i = 2$, lanes 4, 6 and 7 have bit 2 set, so $T$ keeps them and $m = 4$. At $i = 1$, none of them has bit 1 set, so $T$ is unchanged. Lanes 2, 3 and 5 have bit 1 set, but they were dropped at $i = 2$. At $i = 0$, lanes 4 and 7 have bit 0 set and lane 6 does not, so $T$ becomes lanes 4 and 7 and $m = 5$. The worst case is thus 5, reached twice.
\end{example}

\subsection{The result}

After the last block, the program prints the metrics and the integers from which they follow. With free inputs, the integers are multiplied by $2^f$ first (\cref{sec:miter}). They always refer to all $2^n$ assignments of the circuit.

\begin{example}[The result of the 4-bit pair]
\label{ex:result}
The script \code{loa.py}\footnotemark of the repository writes the Verilog miter of an $n$-bit adder and its lower-part OR adder with $k$ approximate bits. For the 4-bit pair of \cref{ex:add4}:
\begin{lstlisting}
$ python3 examples/loa.py 4 3 > add4.v
$ ./sim add4.v examples/gates.genlib
...
wce 4  pwce 0.140625  pe 0.578125  mae 1.375  mse 4
counts: nonzero 148  sum_abs 352  sum_sq 1024  wce_count 36
\end{lstlisting}
The integers are those of \cref{ex:add4}. The ratios are the integers divided by $2^8 = 256$, where \code{pe} is the ER and \code{mae} is the MED. They are $148/256 = 0.578125$ for the ER, $352/256 = 1.375$ for the MED, $1024/256 = 4$ for the MSE and $36/256 = 0.140625$ for the PWCE.
\end{example}
\footnotetext{\href{https://github.com/srini229/sim_simd/blob/main/examples/loa.py}{\code{https://github.com/srini229/sim_simd/blob/main/examples/loa.py}}}

\subsection{Other metrics}
\label{sec:other}

The program does not compute the metrics below the line of \cref{tab:metrics}. The normalised MED is the same sum divided by another constant. The mean error and its variance need the sign of $e$. The sum of $e$ is the sum of $|e|$ over the lanes with $s = 0$ minus that over the lanes with $s = 1$. The population counts of $a_i$ in \cref{sec:counts} would therefore be taken on the two sets of lanes separately. The mean Hamming distance needs a different miter, with the XOR of each pair of outputs instead of the subtractor. It is then the cheapest metric of all, at one population count per output bit and block. The mean relative error distance is the most difficult, since it divides by a value that differs from lane to lane. It requires a divider in the miter or a loop over the lanes that err.

\section{Experimental results}
\label{sec:results}

\subsection{Experimental setup}
\label{sec:setup}

All measurements are from a Linux (Ubuntu 24.04) workstation with an AMD Ryzen 9 7900X processor, which has twelve cores with AVX2 and AVX-512. \tool{sim} is compiled by GCC 14.2 with the flags \code{-O3 -march=native}, and VACSEM by the same compiler with its own settings. By default, \tool{sim} chooses AVX-512 on this machine. Its AVX2 times are from a build with \code{-DNO_AVX512}.

\subsection{A full-size run}
\label{sec:scale}

We first look at a single run. The benchmark set of VACSEM~\cite{vacsem} has 24 approximate 16-bit multipliers. We take the pair with the largest error rate, which the repository has as \code{mult16.cnf}\footnote{\href{https://github.com/srini229/sim_simd/blob/main/examples/mult16.cnf}{\code{https://github.com/srini229/sim_simd/blob/main/examples/mult16.cnf}}}. Its miter has 32 inputs, 33 error bits and 1935 AND nodes. With AVX-512, a block holds 512 assignments, so the $2^{32}$ assignments are $2^{23}$ blocks. The cover of the gates has 1175 instructions, and the whole run takes 2.0\,s on one core (\cref{fig:mult16}). With AVX2, the cover has 1498 instructions, there are twice as many blocks, and the run takes 3.0\,s. The gates take less than a third of the time, partly because only 35\% of their instructions run in a block on average (\cref{sec:limits}). The metrics take the rest. The code and the values kept in memory fit the caches of the core, so the run does not wait for the main memory. Only one of the $2^{32}$ inputs reaches the worst-case error. Random simulation would almost certainly miss it.

\begin{figure}[htb]
\begin{lstlisting}[style=long]
$ taskset -c 2 ./sim examples/mult16.cnf
inputs 32 (32 enumerated), error bits 33, ANDs 1935
AVX-512: 1175 instructions for the gates, 866 loads, stores and copies, 18319 bytes of code, 512 assignments at a time
21 groups, 0 of them with tables (0.0 MB); 35% of the instructions a block by the plan; setup 0.003 s
simulated in 1.971 s, 31% of it in the gates
wce 269521160  pwce 2.328306437e-10  pe 0.09940650617  mae 1580904.923  mse 4.222559745e+14
counts: nonzero 426947693  sum_abs 6789934943830016  sum_sq 1813575601069384043331584  wce_count 1
\end{lstlisting}
\caption{All five metrics of a pair of 16-bit multipliers over its $2^{32}$ input assignments, on one core, with AVX-512.}
\label{fig:mult16}
\end{figure}

\subsection{Comparison with a model counter}
\label{sec:vs-vacsem}

We now compare \tool{sim} with the model counter VACSEM~\cite{vacsem} on its own benchmark set. The set has 675 pairs of an exact and an approximate circuit. In 274 of them, the miter has at most 32 inputs after synthesis. These pairs are within reach of enumeration, and \cref{tab:vacsem} covers all of them. The script \code{suites/vacsem.py}\footnote{\href{https://github.com/srini229/sim_simd/blob/main/suites/vacsem.py}{\code{https://github.com/srini229/sim_simd/blob/main/suites/vacsem.py}}} of the repository builds the miters and runs \tool{sim} on them. Each tool ran one pair at a time on one thread. VACSEM had a limit of 600\,s per metric, and it computes only the ER and the MED. \tool{sim} computes all five metrics, and its times include building the miter.

\begin{table}[htb]
\begin{wide}
\centering
\footnotesize
\caption{Plain enumeration on the 274 pairs of VACSEM's benchmarks with at most 32 inputs, against VACSEM. Seconds are sums over the pairs of a benchmark. Inputs are those that \tool{sim} enumerates, which are none for a pair without error. Nodes are the AND nodes of the largest miter. The last four columns cover the pairs for which VACSEM finishes both of its metrics. They give the number of such pairs, VACSEM's time, ours (miter and \tool{sim} with AVX-512), and the ratio.}
\label{tab:vacsem}
\setlength{\tabcolsep}{0pt}
\begin{tabular*}{\linewidth}{@{\extracolsep{\fill}}lrrrrrrrrrr@{}}
\toprule
 & & & & \multicolumn{3}{c}{Ours, all pairs (s)} & \multicolumn{4}{c}{Pairs VACSEM finishes} \\
\cmidrule(lr){5-7}\cmidrule(l){8-11}
Benchmark & Pairs & Inputs & Nodes & miter & AVX2 & AVX-512 & Pairs & VACSEM (s) & Ours (s) & Ratio \\
\midrule
ctrl & 10 & 5--7 & 40 & 1.0 & 0.01 & 0.01 & 10 & 2.1 & 1.0 & 2.1$\times$ \\
dec & 25 & 8 & 68 & 2.3 & 0.05 & 0.05 & 25 & 7.7 & 2.3 & 3.3$\times$ \\
cavlc & 16 & 10 & 1251 & 5.4 & 0.04 & 0.04 & 16 & 37.6 & 5.5 & 6.9$\times$ \\
int2float & 15 & 11 & 450 & 2.4 & 0.03 & 0.03 & 15 & 10.1 & 2.4 & 4.2$\times$ \\
mac & 15 & 0--12 & 206 & 1.5 & 0.02 & 0.02 & 15 & 3.3 & 1.5 & 2.1$\times$ \\
absdiff & 11 & 0--16 & 164 & 1.0 & 0.02 & 0.02 & 11 & 2.3 & 1.0 & 2.3$\times$ \\
add8 & 7 & 10--16 & 29 & 0.6 & 0.01 & 0.01 & 7 & 0.6 & 0.6 & 1.1$\times$ \\
binsqrd & 12 & 0--16 & 1480 & 3.8 & 0.04 & 0.04 & 12 & 23.9 & 3.9 & 6.2$\times$ \\
mult8 & 10 & 12--16 & 341 & 1.2 & 0.02 & 0.02 & 10 & 4.0 & 1.2 & 3.4$\times$ \\
i2c & 5 & 18--20 & 248 & 0.7 & 0.01 & 0.01 & 5 & 7.7 & 0.7 & 10.5$\times$ \\
mult10 & 22 & 0--20 & 709 & 3.5 & 0.05 & 0.05 & 22 & 16.5 & 3.6 & 4.6$\times$ \\
mult12 & 16 & 24 & 1014 & 3.3 & 0.14 & 0.11 & 16 & 29.3 & 3.4 & 8.6$\times$ \\
sin & 10 & 24 & 12\,578 & 43.2 & 0.54 & 0.44 & 0 & -- & -- & -- \\
mult15 & 22 & 30 & 1660 & 7.4 & 11.6 & 8.1 & 22 & 774.7 & 15.5 & 49.9$\times$ \\
add16 & 10 & 24--32 & 69 & 0.8 & 1.85 & 1.03 & 10 & 2.4 & 1.9 & 1.3$\times$ \\
buttfly & 34 & 32 & 234 & 3.3 & 183.6 & 103.5 & 34 & 66.2 & 106.8 & 0.6$\times$ \\
log2 & 10 & 32 & 61\,335 & 167.1 & 560.7 & 347.4 & 0 & -- & -- & -- \\
mult16 & 24 & 32 & 1957 & 9.5 & 54.6 & 38.5 & 10 & 4044.6 & 20.1 & 200.9$\times$ \\
\midrule
All & 274 & & & 258.0 & 813.2 & 499.4 & 240 & 5033.1 & 171.4 & 29.4$\times$ \\
\bottomrule
\end{tabular*}
\end{wide}
\end{table}

\emph{Agreement.} \tool{sim} finishes all 274 pairs. Its results are the same with AVX2, with AVX-512 and on eight threads. VACSEM finishes the ER on 264 pairs and the MED on 242. Its counts equal ours on every one of them.

\emph{Time.} On the 240 pairs where VACSEM finishes both metrics, \tool{sim} takes 171\,s and VACSEM takes 5033\,s, 29 times as long. The benchmarks fall into three groups. Up to 24 inputs, enumeration takes milliseconds, and most of our time goes to building the miter. VACSEM is 1.1 to 10 times slower on these. The multipliers of 30 and 32 inputs are where model counting struggles. Ten 16-bit pairs alone take 4045\,s of VACSEM's total, against 20\,s for our tool. The butterflies are the exception, and VACSEM is 1.6 times faster on them. Their model counts decompose along the structure of the circuit. Enumeration pays for all $2^{32}$ assignments regardless. These miters are small and err on most inputs, so most of that time goes to the metrics (\cref{sec:limits}). Even without these multipliers, our tool is faster in total, with 136\,s against 214\,s on the other 208 pairs.

\emph{Reach.} On the other 34 pairs, VACSEM does not finish both metrics. These are the sine and logarithm pairs and 14 of the 16-bit multipliers. Enumeration does not depend on how the logic is structured. Its time depends on the number of inputs, the size of the miter and the error bits. A sine pair takes 0.04\,s once its miter is built, and a 16-bit multiplier at most 2.1\,s. Even a logarithm pair, whose miter has 61\,000 nodes, takes at most 40\,s.

\subsection{A library of approximate circuits}
\label{sec:evo}

Our second benchmark set is EvoApproxLib~\cite{evoapprox}, a library of approximate adders and multipliers. Its 2022 release has 552 distinct circuits of 10 to 32 inputs. Each comes as Verilog and as a C model. The script \code{suites/evoapprox.py}\footnote{\href{https://github.com/srini229/sim_simd/blob/main/suites/evoapprox.py}{\code{https://github.com/srini229/sim_simd/blob/main/suites/evoapprox.py}}} of the repository writes the exact adder or multiplier with the same ports for each circuit. It converts both circuits to BLIF with yosys~\cite{yosys}, builds the miter with \code{miter.py} and runs \tool{sim}. \Cref{tab:evo} gives the time of each step on one core.

\begin{table}[htb]
\centering
\small
\caption{Plain enumeration on the 552 circuits of EvoApproxLib, on one core. Seconds are sums over the circuits of a group. Nodes are the AND nodes of the largest miter. The build is the conversion of both circuits to BLIF and the miter.}
\label{tab:evo}
\setlength{\tabcolsep}{0pt}
\begin{tabular*}{\linewidth}{@{\extracolsep{\fill}}lrrrrrr@{}}
\toprule
 & & & & & \multicolumn{2}{c}{\tool{sim} (s)} \\
\cmidrule(l){6-7}
Group & Circuits & Inputs & Nodes & build (s) & AVX2 & AVX-512 \\
\midrule
Adders, 8 and 9 bits & 119 & 16--18 & 105 & 18.6 & 0.19 & 0.19 \\
Adders, 12 bits & 46 & 24 & 140 & 7.6 & 0.11 & 0.10 \\
Adders, 16 bits & 49 & 32 & 216 & 8.4 & 23.8 & 14.1 \\
Multipliers, up to $8 \times 8$ & 246 & 10--16 & 973 & 64.2 & 0.51 & 0.54 \\
Multipliers, $11 \times 11$ & 11 & 22 & 1634 & 5.7 & 0.09 & 0.08 \\
Multipliers, $12 \times 12$ & 41 & 24 & 2261 & 28.1 & 0.89 & 0.65 \\
Multipliers, $16 \times 16$ & 40 & 32 & 4003 & 45.9 & 262.4 & 163.8 \\
\midrule
All & 552 & & & 178.4 & 288.0 & 179.4 \\
\bottomrule
\end{tabular*}
\end{table}

\emph{Agreement.} The AVX2 and AVX-512 runs give the same results on all 552 circuits. The library also allows a check that does not depend on our tool. For the 463 circuits of at most 24 inputs, we ran the C model on every input. Its counts equal ours on all but two circuits. For those two, the C model differs from the Verilog, and a Verilog simulator (Icarus Verilog) gives our counts.

\emph{Time.} The picture is that of \cref{sec:vs-vacsem}. The 463 circuits of up to 24 inputs take less than 2\,s in total, and building their miters takes most of the time. The enumeration time goes to the 89 circuits of 32 inputs. Most 16-bit adders take milliseconds, since their miters leave at most 23 inputs to enumerate (\cref{sec:miter}). A 16-bit multiplier takes 3.7\,s in the median, more than in \cref{tab:vacsem}. Here, the two circuits of a pair share less logic, and their miters are almost twice as large. The whole library takes 179\,s on one core.

\subsection{Comparison across the extensions}
\label{sec:vs-isa}

Part I made the instruction generator portable across three instruction sets. We now look at what the wider registers and the three-input instructions contribute. \Cref{tab:isa} covers the 274 miters of \cref{tab:vacsem} again. It gives the instructions that \tool{sim} chooses for each target, and the time of the whole run with AVX2 and with AVX-512. The NEON counts come from the AArch64 build of \tool{sim}, run under emulation (QEMU).

\begin{table}[htb]
\begin{wide}
\centering
\footnotesize
\caption{The 274 miters across the extensions. Counts are sums over the pairs of a benchmark. They give the AND nodes that the error bits depend on, and the instructions chosen for the gates on each target. Seconds are the whole runs on one core.}
\label{tab:isa}
\setlength{\tabcolsep}{0pt}
\begin{tabular*}{\linewidth}{@{\extracolsep{\fill}}lrrrrrrrrr@{}}
\toprule
 & & & \multicolumn{4}{c}{Instructions for the gates} & \multicolumn{3}{c}{Whole runs (s)} \\
\cmidrule(lr){4-7}\cmidrule(l){8-10}
Benchmark & Pairs & AND nodes & AVX2 & AVX-512 & NEON & NEON, SHA3 & AVX2 & AVX-512 & Ratio \\
\midrule
ctrl & 10 & 248 & 243 & 161 & 243 & 243 & 0.01 & 0.01 & 1.0$\times$ \\
dec & 25 & 1065 & 1065 & 806 & 1065 & 1065 & 0.05 & 0.05 & 1.0$\times$ \\
cavlc & 16 & 17\,094 & 16\,627 & 10\,272 & 16\,262 & 16\,247 & 0.04 & 0.04 & 1.0$\times$ \\
int2float & 15 & 5767 & 5442 & 3459 & 5329 & 5326 & 0.03 & 0.03 & 1.0$\times$ \\
mac & 15 & 1992 & 1588 & 1141 & 1570 & 1557 & 0.02 & 0.02 & 1.0$\times$ \\
absdiff & 11 & 1082 & 947 & 530 & 813 & 810 & 0.02 & 0.02 & 1.0$\times$ \\
add8 & 7 & 150 & 138 & 79 & 138 & 138 & 0.01 & 0.01 & 1.0$\times$ \\
binsqrd & 12 & 15\,960 & 12\,066 & 9889 & 11\,989 & 11\,987 & 0.04 & 0.04 & 0.9$\times$ \\
mult8 & 10 & 2467 & 1874 & 1312 & 1874 & 1861 & 0.02 & 0.02 & 1.0$\times$ \\
i2c & 5 & 812 & 785 & 481 & 768 & 765 & 0.01 & 0.01 & 1.0$\times$ \\
mult10 & 22 & 10\,478 & 7981 & 5910 & 7979 & 7951 & 0.05 & 0.05 & 1.0$\times$ \\
mult12 & 16 & 12\,631 & 9583 & 7207 & 9583 & 9568 & 0.14 & 0.11 & 1.3$\times$ \\
sin & 10 & 125\,458 & 116\,457 & 77\,043 & 114\,834 & 114\,611 & 0.54 & 0.44 & 1.2$\times$ \\
mult15 & 22 & 33\,020 & 25\,239 & 19\,633 & 25\,239 & 25\,223 & 11.6 & 8.1 & 1.4$\times$ \\
add16 & 10 & 555 & 539 & 328 & 537 & 537 & 1.85 & 1.03 & 1.8$\times$ \\
buttfly & 34 & 5913 & 5459 & 3450 & 5416 & 5411 & 183.6 & 103.5 & 1.8$\times$ \\
log2 & 10 & 549\,276 & 492\,846 & 324\,849 & 488\,233 & 487\,950 & 560.7 & 347.4 & 1.6$\times$ \\
mult16 & 24 & 43\,756 & 33\,567 & 26\,331 & 33\,548 & 33\,530 & 54.6 & 38.5 & 1.4$\times$ \\
\midrule
All & 274 & 827\,724 & 732\,446 & 492\,881 & 725\,420 & 724\,780 & 813.2 & 499.4 & 1.6$\times$ \\
\bottomrule
\end{tabular*}
\end{wide}
\end{table}

\emph{Instructions.} With two-input instructions, the cover is about a tenth smaller than the graph, with 732\,000 instructions for 828\,000 AND nodes. With \code{vpternlogq}, it shrinks by another third, to 493\,000 instructions. Every function of three inputs is then one instruction, so every cut of three leaves can be used. NEON gains only about 1\% from its three-input instructions. They compute only a few of the 256 functions of three inputs, and the others are split into smaller cuts. For the gates, NEON is therefore effectively a two-input instruction set with 128 lanes.

\emph{Time.} Over all 274 miters, AVX-512 takes 499\,s and AVX2 takes 813\,s, a factor of 1.6. Below 24 inputs, there is no gain, since those runs are mostly set-up. Above that, the gain depends on where the time goes. It is largest, up to 1.8, where the metrics dominate, as on the adders and the butterflies. Twice the lanes mean half the blocks, and the work on the metrics is done once per block. The gates of the multipliers gain almost nothing, although the cover with \code{vpternlogq} has a fifth fewer instructions. This processor executes a 512-bit operation on 256-bit data paths~\cite{zen4}, so twice the lanes do not mean twice the work per unit of time. Moreover, a three-input instruction overwrites one of its operands, so more values have to be copied (\cref{sec:lookup}).

\subsection{Threads}
\label{sec:par}

Blocks are independent of each other (\cref{sec:threads}), so a run can be split across cores. \Cref{tab:threads} gives the multiplier pair of \cref{fig:mult16} on one to twelve cores, with one thread per core. Each point was run eleven times, and the counts are the same in every run. The fastest run is 7.0 times as fast on eight cores as on one, and 10.2 times on twelve. Two effects keep the speed-up below the number of cores. First, the processor lowers its clock as more cores become active, from 5.6\,GHz on one core to between 5.2 and 5.3\,GHz on twelve. Second, the threads take equal numbers of blocks but not equal work, since the metrics skip what is zero in a block (\cref{sec:counts}). The run then waits for the slowest thread.

\begin{table}[htb]
\centering
\small
\caption{\tool{sim} on the 16-bit multiplier pair, $2^{32}$ assignments, on one to twelve cores: the fastest and the median of eleven runs, and the speed-up of the fastest.}
\label{tab:threads}
\begin{tabular}{@{}llrrrrr@{}}
\toprule
 & threads & 1 & 2 & 4 & 8 & 12 \\
\midrule
AVX-512 & fastest (s) & 1.92 & 1.00 & 0.52 & 0.27 & 0.19 \\
 & median (s) & 1.96 & 1.02 & 0.53 & 0.28 & 0.20 \\
 & speed-up & 1.0 & 1.9 & 3.7 & 7.0 & 10.2 \\
\midrule
AVX2 & fastest (s) & 2.94 & 1.55 & 0.81 & 0.43 & 0.29 \\
 & median (s) & 3.03 & 1.59 & 0.81 & 0.43 & 0.30 \\
 & speed-up & 1.0 & 1.9 & 3.6 & 6.9 & 10.1 \\
\bottomrule
\end{tabular}
\end{table}

\Cref{tab:threads8} repeats the runs of \cref{tab:vacsem,tab:evo} on eight cores, with the same counts on all 826 miters. The 274 pairs take 73\,s instead of 499\,s, and the library takes 27\,s instead of 179\,s. Runs of up to 24 inputs gain little, since their time goes to reading the file and generating the code, which use one thread. The longer runs are 5.5 to 7.2 times as fast. With eight threads, every 16-bit multiplier of the two sets takes at most 1.1\,s, and a logarithm pair at most 5.7\,s. The miters are still built on one thread, so building them now takes most of the time.

\begin{table}[htb]
\centering
\small
\caption{\tool{sim} with one thread and with eight threads on the miters of \cref{tab:vacsem,tab:evo}, with AVX-512 and one run at a time. Seconds are sums over the runs of a row.}
\label{tab:threads8}
\setlength{\tabcolsep}{0pt}
\begin{tabular*}{\linewidth}{@{\extracolsep{\fill}}llrrrr@{}}
\toprule
Set & Miters & Runs & 1 thread (s) & 8 threads (s) & Speed-up \\
\midrule
VACSEM's benchmarks & up to 24 inputs & 182 & 0.89 & 0.67 & 1.3$\times$ \\
 & mult15 & 22 & 8.1 & 1.35 & 6.0$\times$ \\
 & add16 & 2 & 0.99 & 0.18 & 5.5$\times$ \\
 & buttfly & 34 & 103.5 & 16.1 & 6.4$\times$ \\
 & log2 & 10 & 347.4 & 48.6 & 7.2$\times$ \\
 & mult16 & 24 & 38.5 & 6.2 & 6.2$\times$ \\
 & All & 274 & 499.4 & 73.0 & 6.8$\times$ \\
\midrule
EvoApproxLib & up to 24 inputs & 463 & 1.55 & 1.20 & 1.3$\times$ \\
 & 16-bit adders & 49 & 14.1 & 2.0 & 7.0$\times$ \\
 & $16 \times 16$ multipliers & 40 & 163.8 & 23.5 & 7.0$\times$ \\
 & All & 552 & 179.4 & 26.7 & 6.7$\times$ \\
\bottomrule
\end{tabular*}
\end{table}

\tutclosing
\section{Limits}
\label{sec:limits}

\emph{The exponential limit.} Every additional input doubles the total number of operations in a run. The generated AVX2 code evaluates about $10^{10}$ instructions per second on one core, each on 256 assignments. The gates of a miter of $G$ instructions and $n$ inputs therefore take about $G \cdot 2^{n-8} / 10^{10}$ seconds. For $G = 2000$, this is 3\,s at 32 inputs, a minute at 36 and a quarter of an hour at 40, divided by the number of cores. The estimate runs every instruction in every block. \tool{sim} groups the instructions by the inputs that they depend on, and runs a group only in the blocks where one of those inputs changes. On the multiplier pair of \cref{fig:mult16}, this leaves 35\% of the instructions per block.
Enumeration therefore remains practical up to 40 inputs.
The repository has a pair of 20-bit multipliers with 40 inputs (\code{mult20.cnf}\footnote{\href{https://github.com/srini229/sim_simd/blob/main/examples/mult20.cnf}{\code{https://github.com/srini229/sim_simd/blob/main/examples/mult20.cnf}}}). The $2^{40}$ assignments of this pair take about 10 minutes on one core. %

\emph{When the metrics dominate.} The estimate above counts the gates only. A miter with few gates, many error bits and an error on most inputs spends its time in the metrics. Most of this time goes to the pair counts of the MSE, which grow with the square of the number of error bits in use. The butterfly pairs are the extreme case here. They have 234 nodes at most, 35 error bits and an error rate of up to 0.92. The gates of the slowest such pair take 0.2\,s of its 4.6\,s. \tool{sim} computes all five metrics in every run. Wider registers help this part of the work almost in full, since it is proportional to the number of blocks. The metrics take about two thirds of a multiplier run.

\emph{Structure.} Enumeration treats the circuit as a black box of gates. When a model counter decomposes the formula, it can exploit such structure, for instance that the error of an adder is decided by a few carries. Enumeration cannot, and it cannot stop early. This is why VACSEM comes close on the adders and is faster on the butterflies in \cref{tab:vacsem}. It also matters for every circuit past 40 inputs. %

\section{Conclusion}
\label{sec:conclusion}

We presented a bit-parallel simulator using SIMD instructions, built from scratch. The gates run as branch-free machine code, with the values in registers and the inversions folded into the instructions that read them. The instructions are chosen by covering an and-inverter graph with cuts. This makes the generator portable, since a new target needs only a table from truth tables to instructions and an encoder for its machine code. On the 274 miters of \cref{tab:isa}, the two-input cover has about a tenth fewer instructions than the graphs have AND nodes. %

The error analysis of approximate circuits benefits from this simulation, but only if the metrics are computed on the same bit-slices as the gates. Otherwise, they become the bottleneck. The result is a tool whose run time can be estimated before it starts. Up to 32 inputs, it gives all five metrics of each pair of a recent benchmark set in at most about a minute on one core. Its counts match those of a model counter exactly wherever the model counter finishes. For circuits of up to 40 inputs, we therefore recommend starting with enumeration and reserving the formal methods for larger ones.

\appendix
\section{Commands}
\label{sec:commands}

The program builds with one command and has no dependencies. It is tested on x86-64 and ARM64 architectures. The only external library used is in \code{miter.py}; it needs ABC (as \code{yosys-abc}).
\begin{lstlisting}
make          # or: g++ -std=c++17 -O3 -march=native -pthread -o sim sim.cc
make check    # small examples, checked against their counts
make test     # unit tests
# Part I: the full adder
./sim examples/fa5.v examples/gates.genlib  # its five gates
SIM_CACHE_PLAN=2 ./sim examples/fa5.v examples/gates.genlib   # the instructions chosen
./sim --asm fa5.s examples/fa5.v examples/gates.genlib        # the code, as an assembly file
./sim examples/fa.v examples/gates.genlib   # the same adder as two cells
./sim examples/fa.cnf                       # its five gates as clauses
./sim examples/orand.v examples/gates.genlib                  # f = (a | b) & (c | d)
make jit                                    # three gates, compiled as it runs
# Part II: error metrics
./sim examples/add3.v examples/gates.genlib
./sim examples/add3.cnf                     # the same miter after fraiging
python3 examples/loa.py 4 3 > add4.v
./sim add4.v examples/gates.genlib
python3 miter.py exact.blif approx.blif miter.cnf
./sim miter.cnf                             # all four metrics
./sim miter.v gates.genlib
SIM_THREADS=8 ./sim miter.cnf
./sim examples/mult16.cnf                   # the pair of the full-size run
# the benchmark sets
python3 suites/vacsem.py VACSEM
python3 suites/evoapprox.py evoapproxlib
\end{lstlisting}
With \code{SIM_CACHE_PLAN=2}, the program prints every instruction that it has chosen. With \code{--asm}, it writes the code as an assembly file. Each instruction there is followed by its bytes, by what it computes on the nets of the netlist, and by the gates that it stands for with their lines, so that the code can be checked against the netlist by hand. The command \code{make jit} builds and runs \code{examples/jit_min.c}, the program of \cref{ex:jit}, and runs on an x86-64 processor. The script \code{suites/vacsem.py} builds and runs the miters of \cref{tab:vacsem}, and \code{suites/evoapprox.py} those of \cref{tab:evo}.  The \code{README} of the repository describes the input formats, the examples and the tests.

\vspace{-3mm}

\section*{Acknowledgement}
\addcontentsline{toc}{section}{Acknowledgement}

The author thanks Prof.~Vinita Vasudevan, Department of Electrical Engineering, Indian Institute of Technology Madras, for introducing the author to the exact error analysis of approximate circuits and to alternative model-counting techniques, and for long explanations and discussions of both.

The core ideas behind the simulator, its design and the plan of this tutorial are the author's. The author used Claude, an AI model from Anthropic, through Claude Code. Under the author's direction, it wrote much of the code and the first drafts of the text and the figures, and it ran the tests and the measurements. The author revised the code, rewrote much of the text, added illustrations and examples, and checked the results. The author is responsible for the content.

\vspace{-3mm}
\bibliographystyle{IEEEtran}
\addcontentsline{toc}{section}{References}
{\small\let\MakeUppercase\relax\makeatletter\let\tut@list\list\def\list#1#2{\tut@list{#1}{#2\setlength{\itemsep}{3pt plus 1pt}\setlength{\parsep}{0pt}}}\makeatother
\bibliography{refs}}

\begin{thebibliography}{10}
\providecommand{\url}[1]{#1}
\csname url@samestyle\endcsname
\providecommand{\newblock}{\relax}
\providecommand{\bibinfo}[2]{#2}
\providecommand{\BIBentrySTDinterwordspacing}{\spaceskip=0pt\relax}
\providecommand{\BIBentryALTinterwordstretchfactor}{4}
\providecommand{\BIBentryALTinterwordspacing}{\spaceskip=\fontdimen2\font plus
\BIBentryALTinterwordstretchfactor\fontdimen3\font minus
  \fontdimen4\font\relax}
\providecommand{\BIBforeignlanguage}[2]{{%
\expandafter\ifx\csname l@#1\endcsname\relax
\typeout{** WARNING: IEEEtran.bst: No hyphenation pattern has been}%
\typeout{** loaded for the language `#1'. Using the pattern for}%
\typeout{** the default language instead.}%
\else
\language=\csname l@#1\endcsname
\fi
#2}}
\providecommand{\BIBdecl}{\relax}
\BIBdecl

\bibitem{hss}
Z.~Barzilai, J.~L. Carter, B.~K. Rosen, and J.~D. Rutledge, ``{HSS}---a
  high-speed simulator,'' \emph{IEEE Transactions on Computer-Aided Design of
  Integrated Circuits and Systems}, vol.~6, no.~4, pp. 601--617, 1987.

\bibitem{aycock}
J.~Aycock, ``A brief history of just-in-time,'' \emph{ACM Computing Surveys},
  vol.~35, no.~2, pp. 97--113, 2003.

\bibitem{knuth4a}
D.~E. Knuth, \emph{The Art of Computer Programming, Volume 4A: Combinatorial
  Algorithms, Part 1}.\hskip 1em plus 0.5em minus 0.4em\relax Addison-Wesley,
  2011.

\bibitem{abc}
R.~Brayton and A.~Mishchenko, ``{ABC}: An academic industrial-strength
  verification tool,'' in \emph{Computer Aided Verification (CAV)}, ser. LNCS,
  vol. 6174.\hskip 1em plus 0.5em minus 0.4em\relax Springer, 2010, pp. 24--40.

\bibitem{mockturtle}
M.~Soeken, H.~Riener, W.~Haaswijk, E.~Testa, B.~Schmitt, G.~Meuli, F.~Mozafari,
  S.-Y. Lee, A.~T. Calvino, D.~S. Marakkalage, and G.~{De Micheli}, ``The
  {EPFL} logic synthesis libraries,'' arXiv:1805.05121, 2018.

\bibitem{biham}
E.~Biham, ``A fast new {DES} implementation in software,'' in \emph{Fast
  Software Encryption (FSE)}, ser. LNCS, vol. 1267.\hskip 1em plus 0.5em minus
  0.4em\relax Springer, 1997, pp. 260--272.

\bibitem{kasper}
E.~K{\"a}sper and P.~Schwabe, ``Faster and timing-attack resistant {AES-GCM},''
  in \emph{Cryptographic Hardware and Embedded Systems (CHES)}, ser. LNCS, vol.
  5747.\hskip 1em plus 0.5em minus 0.4em\relax Springer, 2009, pp. 1--17.

\bibitem{belady}
L.~A. Belady, ``A study of replacement algorithms for a virtual-storage
  computer,'' \emph{IBM Systems Journal}, vol.~5, no.~2, pp. 78--101, 1966.

\bibitem{flowmap}
J.~Cong and Y.~Ding, ``{FlowMap}: An optimal technology mapping algorithm for
  delay optimization in lookup-table based {FPGA} designs,'' \emph{IEEE
  Transactions on Computer-Aided Design of Integrated Circuits and Systems},
  vol.~13, no.~1, pp. 1--12, 1994.

\bibitem{areaflow}
V.~Manohararajah, S.~D. Brown, and Z.~G. Vranesic, ``Heuristics for area
  minimization in {LUT}-based {FPGA} technology mapping,'' \emph{IEEE
  Transactions on Computer-Aided Design of Integrated Circuits and Systems},
  vol.~25, no.~11, pp. 2331--2340, 2006.

\bibitem{prioritycuts}
A.~Mishchenko, S.~Cho, S.~Chatterjee, and R.~Brayton, ``Combinational and
  sequential mapping with priority cuts,'' in \emph{IEEE/ACM International
  Conference on Computer-Aided Design (ICCAD)}, 2007, pp. 354--361.

\bibitem{verilator}
W.~Snyder, ``Verilator,'' \url{https://www.veripool.org/verilator/}, 2024.

\bibitem{aig}
A.~Kuehlmann, V.~Paruthi, F.~Krohm, and M.~K. Ganai, ``Robust {Boolean}
  reasoning for equivalence checking and functional property verification,''
  \emph{IEEE Transactions on Computer-Aided Design of Integrated Circuits and
  Systems}, vol.~21, no.~12, pp. 1377--1394, 2002.

\bibitem{intelsdm}
\emph{Intel 64 and {IA-32} Architectures Software Developer's Manual, Volume 2:
  Instruction Set Reference}, Intel Corporation, 2024.

\bibitem{armarm}
\emph{Arm Architecture Reference Manual for {A}-profile Architecture}, Arm
  Limited, 2024, {DDI} 0487.

\bibitem{mula}
W.~Mu{\l}a, N.~Kurz, and D.~Lemire, ``Faster population counts using {AVX2}
  instructions,'' \emph{The Computer Journal}, vol.~61, no.~1, pp. 111--120,
  2018.

\bibitem{linearscan}
M.~Poletto and V.~Sarkar, ``Linear scan register allocation,'' \emph{ACM
  Transactions on Programming Languages and Systems}, vol.~21, no.~5, pp.
  895--913, 1999.

\bibitem{han}
J.~Han and M.~Orshansky, ``Approximate computing: An emerging paradigm for
  energy-efficient design,'' in \emph{IEEE European Test Symposium (ETS)},
  2013, pp. 1--6.

\bibitem{mittal}
S.~Mittal, ``A survey of techniques for approximate computing,'' \emph{ACM
  Computing Surveys}, vol.~48, no.~4, pp. 62:1--62:33, 2016.

\bibitem{macaco}
R.~Venkatesan, A.~Agarwal, K.~Roy, and A.~Raghunathan, ``{MACACO}: Modeling and
  analysis of circuits for approximate computing,'' in \emph{IEEE/ACM
  International Conference on Computer-Aided Design (ICCAD)}, 2011, pp.
  667--673.

\bibitem{vasicek}
Z.~Vasicek, ``Formal methods for exact analysis of approximate circuits,''
  \emph{IEEE Access}, vol.~7, pp. 177\,309--177\,331, 2019.

\bibitem{vacsem}
C.~Meng, H.~Wang, Y.~Mai, W.~Qian, and G.~{De Micheli}, ``{VACSEM}: Verifying
  average errors in approximate circuits using simulation-enhanced model
  counting,'' in \emph{Design, Automation and Test in Europe (DATE)}, 2024.

\bibitem{mcac}
S.~Ramprasath, S.~Siddharthan, M.~G. K.~S. Charan, and V.~Vasudevan, ``{MCAC}:
  A model counting algorithm for exact computation of error metrics of
  approximate circuits,'' arXiv:2411.10037, 2024.

\bibitem{liang}
J.~Liang, J.~Han, and F.~Lombardi, ``New metrics for the reliability of
  approximate and probabilistic adders,'' \emph{IEEE Transactions on
  Computers}, vol.~62, no.~9, pp. 1760--1771, 2013.

\bibitem{loa}
H.~R. Mahdiani, A.~Ahmadi, S.~M. Fakhraie, and C.~Lucas, ``Bio-inspired
  imprecise computational blocks for efficient {VLSI} implementation of
  soft-computing applications,'' \emph{IEEE Transactions on Circuits and
  Systems I: Regular Papers}, vol.~57, no.~4, pp. 850--862, 2010.

\bibitem{fraig}
A.~Mishchenko, S.~Chatterjee, R.~Jiang, and R.~K. Brayton, ``{FRAIGs}: A
  unifying representation for logic synthesis and verification,'' EECS
  Department, University of California, Berkeley, ERL Technical Report, 2005.

\bibitem{rewrite}
A.~Mishchenko, S.~Chatterjee, and R.~Brayton, ``{DAG}-aware {AIG} rewriting: A
  fresh look at combinational logic synthesis,'' in \emph{Design Automation
  Conference (DAC)}, 2006, pp. 532--535.

\bibitem{evoapprox}
V.~Mrazek, R.~Hrbacek, Z.~Vasicek, and L.~Sekanina, ``{EvoApprox8b}: Library of
  approximate adders and multipliers for circuit design and benchmarking of
  approximation methods,'' in \emph{Design, Automation and Test in Europe
  (DATE)}, 2017, pp. 258--261.

\bibitem{yosys}
C.~Wolf, ``Yosys open synthesis suite,'' in \emph{Online resource}, 2013.

\bibitem{zen4}
\emph{Software Optimization Guide for the {AMD} {Zen4} Microarchitecture},
  Advanced Micro Devices, 2023, publication no.~57647.

\end{thebibliography}

\end{document}